*Review Article*[1]

# Polycrystalline Ferroelectric Nanotubes and Related Functional Materials: From Fabrication to Wearable Electronics

Jiyong Hyun[1,#], See-eun Tae[1,#], Dong Gwon Heo[1,#], Jun Yeong Heo[1,#], Si Hyeok Yang[2,#], Iksoo Jeon[1], Na Young Lee[2], Minkyu Jeong[1], Jin Woo Choi[3,*], Deok-Yong Cho[1,*], Hong Seok Lee[1,*], Sang Don Bu[1,4,*]

[1]Department of Physics, Jeonbuk National University, Jeonju 54896, Republic of Korea

[2]Department of Physics, Kongju National University, Gongju 32588, Republic of Korea

[3]Department of Data Information and Physics, Kongju National University, Gongju 32588, Republic of Korea

[4]Research Institute of Physics and Chemistry, Jeonbuk National University, Jeonju 54896, Republic of Korea

***Corresponding authors**

Jin Woo Choi: jinwoo.choi@kongju.ac.kr

Deok-Yong Cho: zax@jbnu.ac.kr

Hong Seok Lee: hslee1@jbnu.ac.kr

Sang Don Bu: sbu@jbnu.ac.kr

# JH, ST, DGH, JYH, and SHY contributed equally.

## Abstract

Polycrystalline ferroelectric nanotubes provide a three-dimensional architecture in which the radius, wall thickness, and mechanical boundary conditions can modify the strain, polarization, and domain configurations. Understanding these relationships requires controlled fabrication and measurements that connect the local atomic environments with macroscopic functions. This introductory review brings together four complementary aspects of ferroelectric nanotube functionalization. We first describe the template-directed fabrication and development of polycrystalline nanotube architectures for investigating the curvature, strain gradients, and finite-size effects. We demonstrate the use of X-ray absorption spectroscopy as a probe for local coordination and ionic displacements. Then, we discuss how growth kinetics and compositional control tune the size and emission wavelength of halide perovskite nanocrystals and how ligand chemistry, surface passivation, and encapsulation can improve the emission efficiency and stability. Understanding these effects provides a basis for exploring how nanotube polarization and nanocrystal surface chemistry influence interfacial charge transfer and light emission in ferroelectric nanotube–nanocrystal hybrids. Finally, we present solution-processed fiber-shaped devices for energy harvesting, storage, light emission, transistor operation, and environmental sensing. These developments have established a basis for combining oxide ferroelectrics, optically active nanocrystals, and flexible fiber architectures. The proposed integration connects the dielectric polarization, interface-controlled charge transfer, and mechanically compliant fiber processing. The central perspective is that geometry, local structure, and interface chemistry must be considered when translating nanoscale properties into wearable electronics.

[1] This review is an English translation and integration of four articles originally published in Korean in Physics and High Technology 35(10) (2026).

**Keywords:** Polycrystalline ferroelectric nanotubes, Local structure, X-ray spectroscopy, Perovskite nanocrystals, Solution processing, Wearable electronics

# 1 Introduction

Ferroelectrics are a prominent class of functional materials that exhibit a spontaneous polarization even in the absence of an external electric field, and their polarization direction can be reversed by applying an electric field. In particular, perovskite oxide ferroelectrics, such as $Pb(Zr,Ti)O_3$ (PZT) and $PbTiO_3$ (PTO), have long been studied because of their excellent ferroelectric and piezoelectric properties, not only in fundamental physics but also as key materials for sensors, actuators, memories, and energy-harvesting devices [1]. Recent developments have extended these functions beyond those of conventional bulk ceramics and substrate-supported films. Ferroelectric hafnium- and zirconium-based oxides have attracted significant attention owing to their compatibility with semiconductor processing [2]. Freestanding oxide membranes provide another route for mechanical compliance by releasing substrate constraints, and their polarization response can be used in flexible energy harvesters [3, 4]. At the nanoscale, spatially varying polarization configurations, including vortices and other topological textures, broaden the description of ferroelectricity from a uniform order parameter to an order distributed in space [5, 6].

These advances have motivated a common question: How can the size, shape, and associated mechanical state be used to control functional properties? Nanotubes are particularly useful because their inner and outer surfaces, wall thickness, and radius define their confined cylindrical geometry. Depending on the fabrication route and mechanical boundary conditions, this geometry can modify surface stress, strain distributions, and electrostatic boundary conditions. Strain gradients couple to polarization, while surface stress and confinement can alter the balance between competing polar states [7, 8, 9, 10]. Therefore, geometry provides an additional design variable.

A coordinated approach to ferroelectric nanotube functionalization connects four complementary research directions [11, 12, 13, 14, 15]. Controlled nanotube synthesis provides the structures required to examine size and curvature. Element-specific X-ray spectroscopy connects the local coordination environments with electronic states and ionic displacements. Halide perovskite nanocrystals offer tunable emissions and can be deposited from solution as the light-emitting components of hybrid structures. Growth kinetics and composition influence the nanocrystal size, morphology, and emission wavelength, whereas surface passivation and encapsulation help improve the emission efficiency and stability. These properties have motivated studies on the influence of nanotube polarization and nanocrystal surface chemistry on interfacial charge transfer and light emission. Fiber-shaped electronics provide a device architecture that can accommodate deformation and can be incorporated into textiles. Oxide ferroelectrics and halide perovskite nanocrystals contribute different functions to this framework, and the optical efficiency of the latter does not establish ferroelectric or piezoelectric behavior by itself.

This review describes the progression from material preparation to structural analysis and device implementation. Section 2 discusses the nanotube fabrication, wall thickness control, and research on their electrical properties. Section 3 explains the principles and capabilities of X-ray absorption spectroscopy and introduces case studies of three different ferroelectric systems. Section 4 reviews how growth and compositional control tune nanocrystal emission, and how surface passivation and encapsulation improve emission efficiency and stability, with implications for the design of nanotube–nanocrystal interfaces. Section 5 describes solution-processed fiber-shaped devices for energy harvesting, storage, and utilization. Section 6 considers these developments and identifies the experimental connections required to realize hybrid nanotube-based wearable systems.

# 2 Ferroelectric nanotubes: From fabrication to property control

Perovskite oxide ferroelectrics such as PZT and PTO have been extensively investigated because their polarization couples strongly with mechanical deformation. PZT is widely used in piezoelectric devices, with longitudinal piezoelectric coefficients commonly reported in the range of 200–600 pC $N^{-1}$ depending on composition, microstructure, and measurement conditions [1, 11]. Extending these materials from bulk ceramics and planar films to nanotubes makes it possible to examine how a confined three-dimensional geometry changes the structural and electrical responses.

Research on ferroelectric nanotubes has initially focused on their reproducible synthesis and structural control. Template-directed routes using nanoporous anodic alumina (n-PAA) enabled ordered PZT nanotube arrays and provided control over tube dimensions [16, 17]. The subsequent development of wall-thickness control and functional devices has shifted the focus toward the relationships between fabrication, geometry, crystal structure, and polarization. These developments are summarized below.

## 2.1 Template-directed fabrication using anodic alumina template

In the template-directed sol–gel method, the vertically aligned pores of an n-PAA template define the outer diameter and length of the nanotubes. A precursor solution with the required PZT or PTO composition is introduced into the template, where it wets the pore walls and forms a thin precursor layer. Selective coating of the walls rather than complete filling of the pores is essential for obtaining hollow nanotubes instead of nanowires. Drying and thermal treatment remove the solvent and organic species and convert the deposited precursor into an oxide layer. Repeated infiltration and drying increase the wall thickness, and the precursor concentration and coating conditions provide additional control [16, 17].

After the desired thickness is obtained, the final heat treatment crystallizes the precursor-derived oxides. Temperature and duration determine the phase formation, crystallinity, grain growth, and structural integrity. In PZT, the competition between pyrochlore-related phases and the ferroelectric perovskite phase makes the crystallization conditions particularly important. Reactions between the precursor species and alumina template must also be considered when evaluating the composition and phase development [18]. The selective removal of n-PAA yields freestanding nanotubes or nanotube arrays. Alternatively, the template can be retained to support the tubes during characterization or device assembly.

The resulting tube walls consist of nanoscale crystallites with grain boundaries and potentially different crystallographic orientations. This microstructure influences the strain relaxation, domain behavior, and electromechanical response. Figure 1 shows the relationship between the n-PAA template, nanotube geometry, and polarization–electric field response. Ferroelectric hysteresis in ordered PZT nanotubes demonstrates that switchable polarization can be retained in very thin tube walls [17]. The reported difference between freestanding and template-clamped nanotubes further emphasizes that mechanical constraints can alter the measured piezoresponse [11]. Consequently, the dimensions and boundary conditions must be considered when comparing nanotube properties.

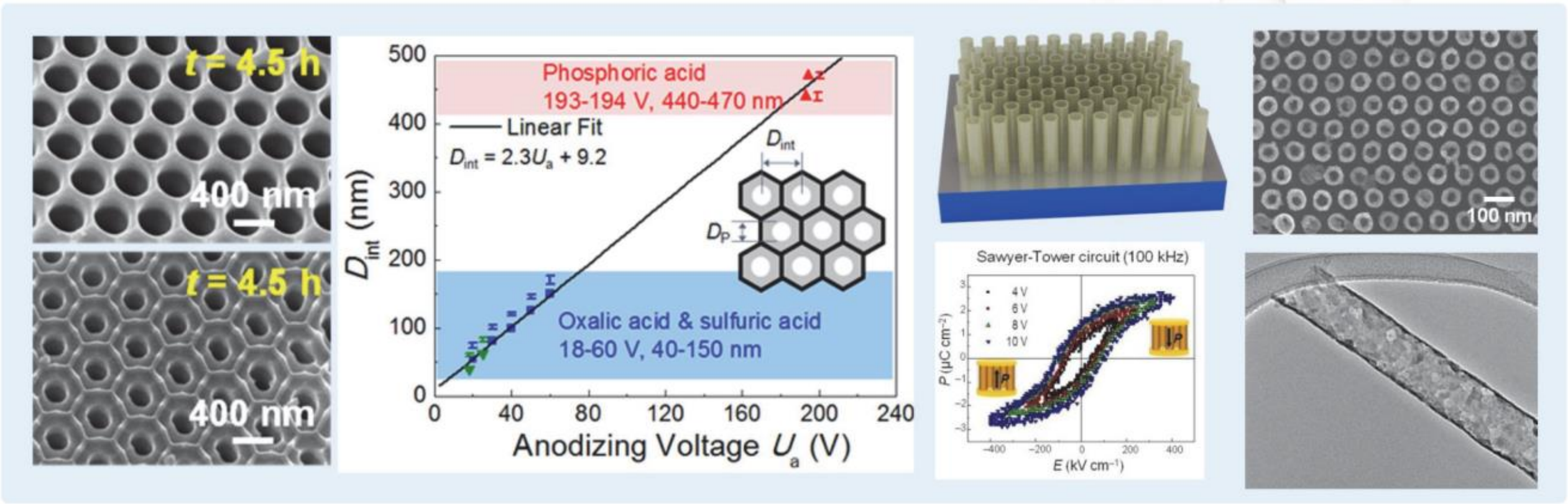

**Fig. 1** Nanotubes fabricated using the template-directed sol–gel method. The panels show top and bottom views of an n-PAA template, the interpore distance ($D_{int}$) as a function of anodization voltage ($U_a$), a nanotube-array schematic and polarization ($P$)–electric field ($E$) hysteresis loop, and a typical scanning electron microscopy (SEM) image of the nanotube array and a typical transmission electron microscopy (TEM) image of an individual tube. Adapted from [11]

## 2.2 Wall thickness and electromechanical functionality

The wall thickness is a physical design parameter and fabrication variable. Changing this modifies the fraction of atoms near the surface, available volume for domain formation, crystallization process, and mechanical constraints within the wall. Therefore, studies on PZT and PTO nanotubes have examined the relationships between thermal processing, crystal structure, strain, and optical properties [18, 19, 20, 21]. Repeated sol–gel deposition provides a practical means of varying the wall thickness over the nanometer scale; however, comparisons must account for changes in the grain structure and phase composition that may accompany this variation.

The cylindrical architecture also offers a route for harvesting mechanical energy from deformations along different directions. Flexible piezoelectric nanogenerators based on PTO nanotube arrays have demonstrated energy conversion under multidirectional mechanical excitation [22]. This response arises from the combination of the piezoelectric material, three-dimensional arrangement of the tubes, and device-level distribution of stress. Therefore, the response should be evaluated for the complete architecture, rather than being attributed to a single geometric parameter. These results establish a connection between template-directed synthesis and functional devices and motivated further investigation of geometry-dependent properties.

## 2.3 Polycrystalline nanotubes and curvature-related effects

In polycrystalline nanotubes, grain boundaries, grain orientations, defects, and curvature can affect the measured response. Crystalline continuity reduces some of these competing contributions and allows the geometry to be investigated more directly. Therefore, ongoing work combines epitaxial film growth with nanoscale patterning and selective etching to develop high-quality PZT nanotube architectures [11]. The objective is to retain well-defined crystallographic relationships while introducing a three-dimensional curved geometry. The actual lattice orientation and strain distribution must be established experimentally, because a cylindrical external shape alone does not determine the crystallographic state of nanotube wall [7, 23].

Transmission electron microscopy (TEM) resolves the local crystal structures, interfaces, and domains across the tube wall. X-ray diffraction (XRD) and reciprocal-space mapping characterize the average lattice parameters and strain states. Piezoresponse force microscopy (PFM) probes local electromechanical behavior and switching, and X-ray spectroscopy provides element-specific information on coordination and electronic states. Theoretical models incorporating tube dimensions, elastic and electrostatic boundary conditions, and material parameters can then be compared with the observed polarization and domain configurations [5, 6]. This approach connects geometric control to a physical interpretation of the resulting response.

### 2.4 Domain structures and finite size effects

The research themes summarized in Fig. 2 include domain dynamics, strain–polarization coupling, finite-size effects, piezoelectric response, nanogenerators, and piezo-phototronic functionality [11]. The fabrication and physical analysis are closely connected in this framework. Controlled tube dimensions and crystallinity are required to isolate the relevant mechanisms, and the resulting understanding provides criteria for designing functional architectures. Composition and interface engineering remain important approaches, as illustrated by studies on morphotropic phase control in related ferroelectrics [24]. However, geometric control adds another degree of freedom.

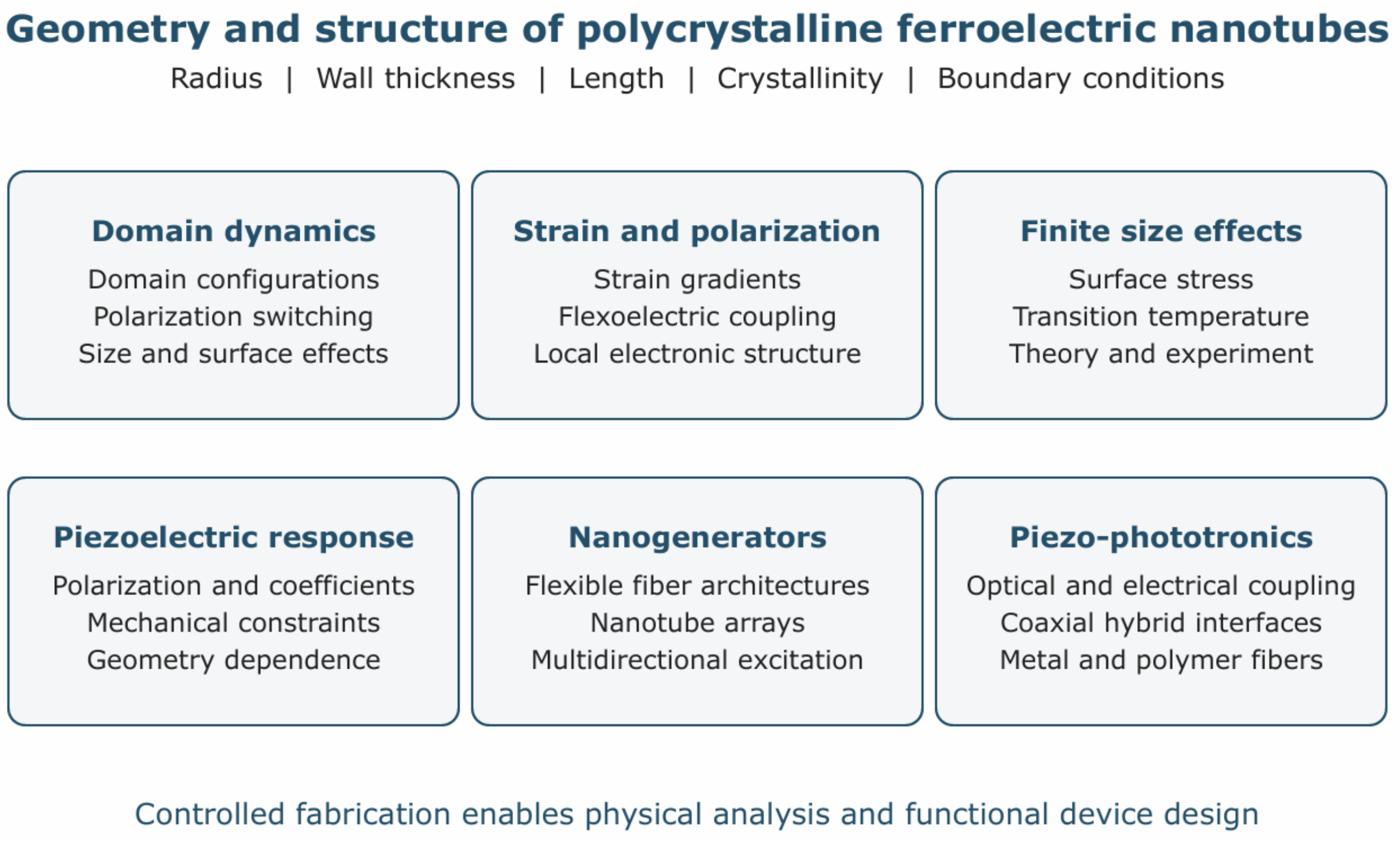

**Fig. 2** Research themes linking ferroelectric nanotube geometry to physical properties and device functions. The schematic summarizes domain dynamics, strain–polarization coupling, finite-size effects, piezoelectric response, nanogenerators, and piezo-phototronic applications. Translated in English from the research overview in [11]

Confinement does not lead to universal size dependence. Conventional finite-size arguments often predict the suppression of ferroelectric order or a reduction in transition temperature as the characteristic dimension decreases; however, the outcome depends on the surface, elastic, and electrostatic contributions [8, 9]. For ferroelectric nanotubes, theoretical work predicts that surface tension and geometry can enhance polarization or increase the transition temperature under suitable conditions [10]. Systematic dimensional control is required to test these predictions and identify relevant surface and boundary conditions.

The occurrence of polarization enhancement depends on the balance of the domain wall energy, depolarizing fields, strain, and surface conditions [5, 6]. TEM, PFM, spatially resolved X-ray spectroscopy, and theoretical calculations can be used to examine these configurations and their switching dynamics. Varying the wall thickness, tube height, and strain provides a means of investigating the stability of enhanced polarization. Extension to other functional oxides and coaxial or heterostructured tubes would enable the comparison of the roles of curvature across materials with different coupled properties.

### 2.5 Hybrid structures and the route to fiber devices

The Global Basic Research Laboratory program initiated in 2025 organizes these activities around ferroelectric nanotube functionalization [11, 15]. Our program includes fabrication capability for wall thicknesses of approximately 5–100 nm. This range provides a basis for studying the effects of the radius, wall thickness, length, and surface-to-volume ratio on the domain structure, transition behavior, polarization, and piezoelectric response. The program connects the nanotube fabrication, local structural analysis, nanocrystal integration, and flexible fiber processing, as outlined in Fig. 3.

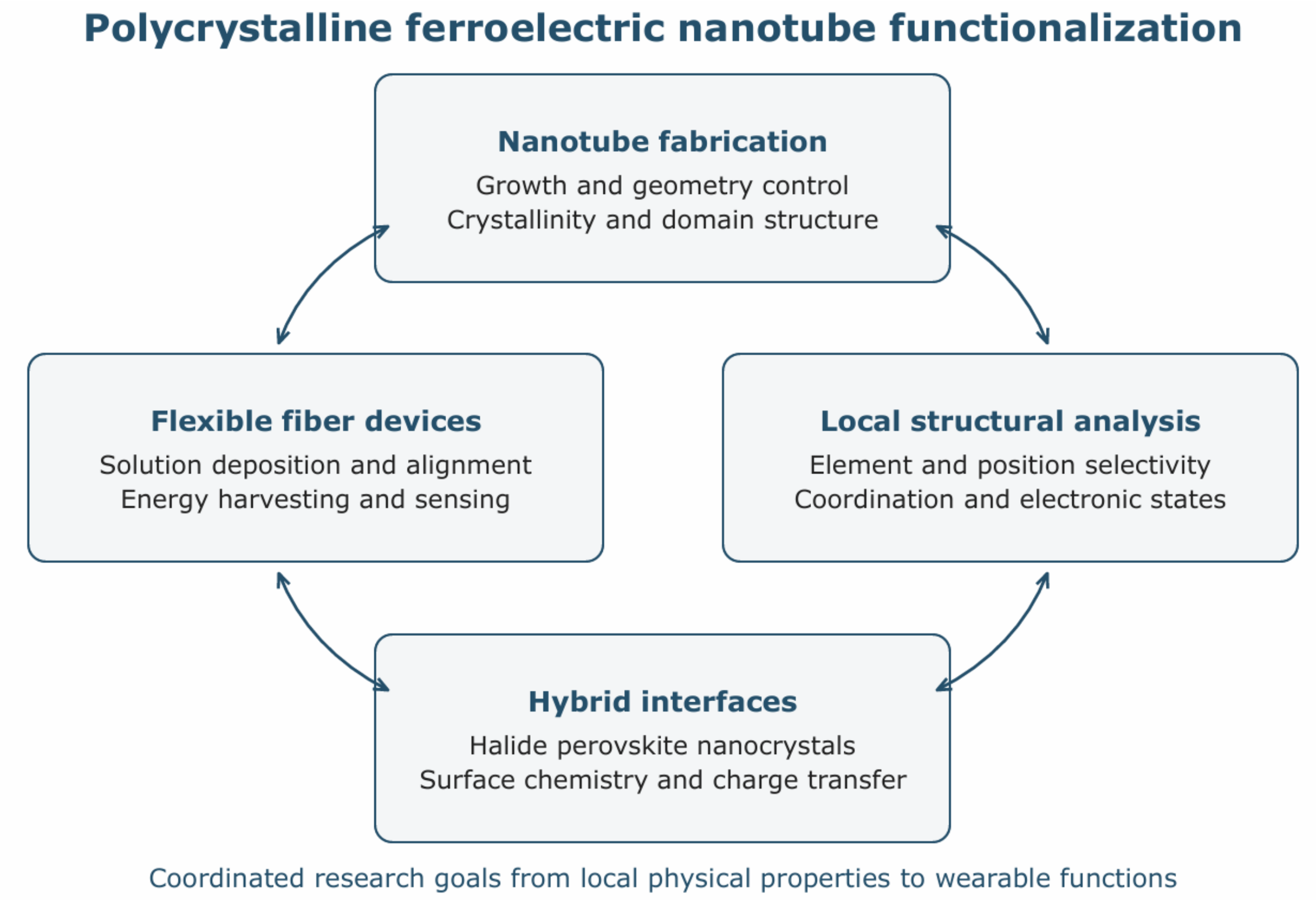

**Fig. 3** Integrated research framework for polycrystalline ferroelectric nanotube functionalization. Nanotube growth, local structural analysis, nanocrystal-based hybrid interfaces, and flexible fiber processing form a connected program. The hybrid and wearable architectures are research objectives, and the arrows indicate exchange of design and characterization information. Translated in English from [11]

The next step involves combining ferroelectric nanotubes with halide perovskite nanocrystals in coaxial or surface-functionalized hybrid structures. Controlling the nanocrystal size, shape, and composition allows the interface chemistry and electronic structure to vary. Measurements of the charge transfer, local coordination, and polarization are required to determine whether the interface improves the electromechanical or optoelectronic response. Therefore, the program combines hybrid fabrication with spectroscopic and electrical measurements to relate the interfacial modifications to the functional response.

Device development requires processing nanotubes into flexible architectures. One approach involves dispersing preformed polycrystalline nanotubes and depositing or aligning them onto one-dimensional substrates. This separates the conditions required to synthesize the functional oxide from the thermal and chemical constraints of the flexible fibers. Combining these coatings with compliant electrodes can connect nanotube-based energy harvesting to sensing and other wearable functions. Related demonstrations using flexible nanotube arrays and freestanding ferroelectric films establish useful precedents [3, 4, 22]. The broader objective is to use controlled fabrication to reveal geometry-dependent physics and translate that understanding into material and device design.

## 3 X-ray spectroscopy study of local structure in ferroelectrics

X-ray absorption spectroscopy (XAS) is an analytical technique that selectively probes the electronic states and local bonding environments of specific elements [25, 26, 27]. It has been widely used to investigate the local structures of transition-metal oxides. Because it provides element-resolved information about electronic structure, XAS is particularly valuable in ferroelectrics, in which the coordination geometry of ions directly influences material properties.

This section explains the origin of the element specificity of XAS (Fig. 4) and introduces several examples of its application to the study of ionic coordination environments in ferroelectrics [12]. Distinguishing different structural phases associated with ferroelectricity is relatively straightforward. Two examples are discussed: an overall change in crystal structure in $(Hf,Zr)O_2$ thin films (Fig. 5) and a change in the relative fractions of coexisting phases near a phase boundary in $Bi_{0.50}Na_{0.39}K_{0.11}TiO_3$ (BNKT) mixed with $BaBi_2Nb_2O_9$ (BBN), hereafter BNKT+BBN (Fig. 6). By contrast, determining the direction of ferroelectric ionic displacements is more challenging and requires careful experimental design and precise analysis. This issue is illustrated using an XAS study of a PTO ferroelectric nanotube (Fig. 7).

### 3.1 Element selectivity and local structure analysis

XAS measures the absorption coefficient of a sample as a function of incident X-ray energy [25, 26, 27], as illustrated schematically in Fig. 4. When a material is irradiated with X-rays, whose energies range from tens to hundreds of thousands of electronvolts, core-level electrons in its constituent atoms primarily absorb the incident energy and become excited. These photoelectrons undergo transitions into unoccupied electronic states. Some photoelectrons with sufficient energy to overcome the work function escape from the sample and can be detected. Analysis of their kinetic energies forms the basis of X-ray photoelectron spectroscopy [25, 27].

By contrast, most excited photoelectrons are scattered by surrounding atoms while leaving a hole in the core level and are subsequently reabsorbed by the original atom. Their contribution is related to the X-ray absorption coefficient. Consequently, measuring the absorption coefficient as a function of incident X-ray energy provides an approximate picture of the unoccupied electronic states above the Fermi level. Because these states depend on the arrangement of neighboring atoms, the spectrum contains information about the coordination environment of the absorbing element. Furthermore, core-level energies are quantized and well separated among elements. By scanning the incident energy near the characteristic resonance energy, or absorption edge, of an element of interest, one can selectively probe its local coordination environment [25, 26].

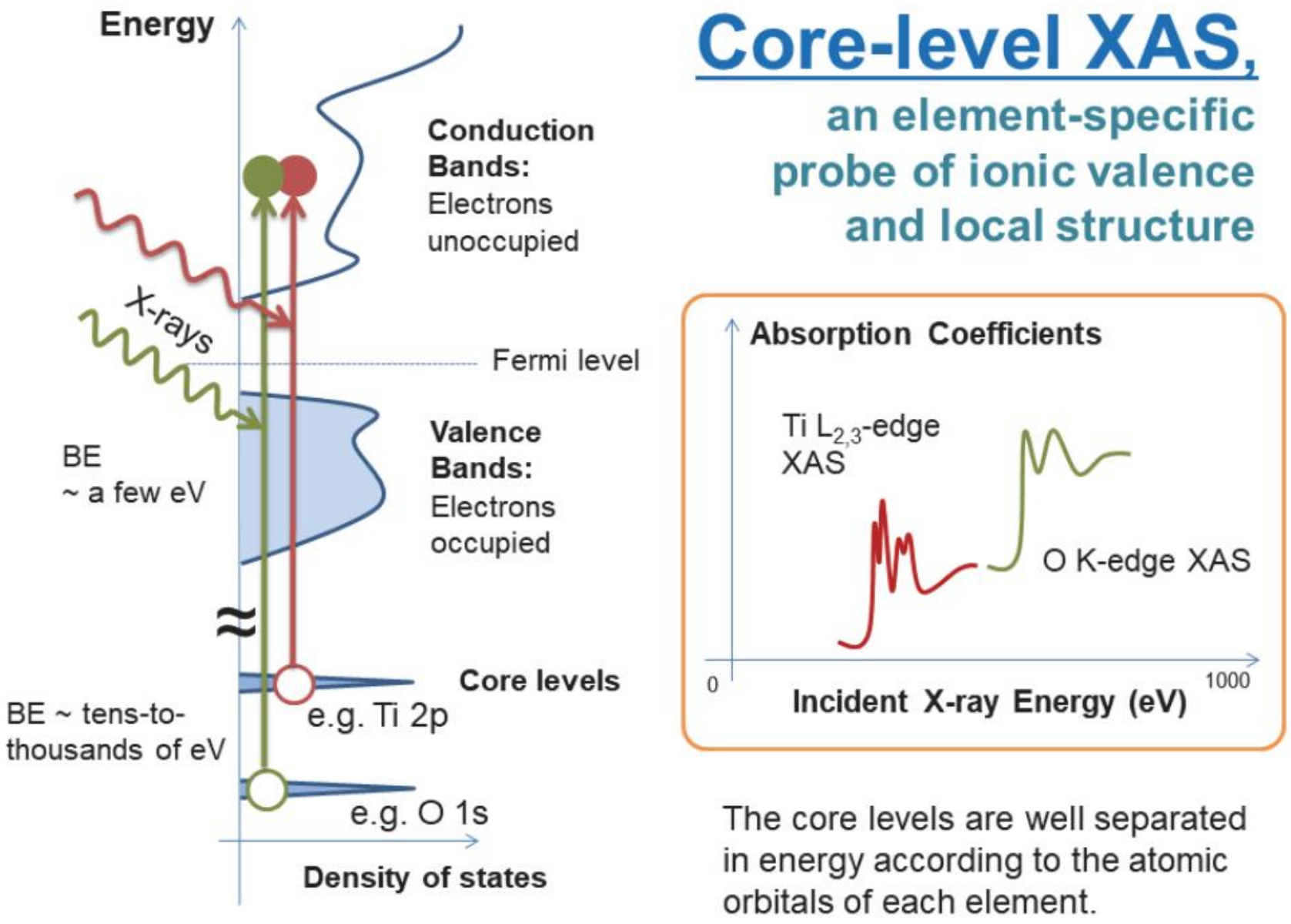

**Fig. 4** Principles of X-ray absorption spectroscopy (XAS) for investigating the ionic valence and local structure. Reproduced from [12]

Moreover, for an oriented sample, the absorption probability depends on the direction of the incident electric-field vector relative to the relevant orbitals and bonds. Comparing spectra recorded with different linear polarizations therefore provides information on electronic anisotropy and local coordination. In a nanotube array, the tube axis and cross-sectional plane define useful reference directions. Polarization-dependent measurements can be combined with spectral simulations to test whether ionic displacements are predominantly axial or transverse.

### 3.2 Local phase evolution in hafnium zirconium oxides

The crystal structure of $(Hf,Zr)O_2$ thin films varies between monoclinic and tetragonal structures depending on the Hf:Zr ratio [28]. In particular, the equimolar composition is known to exhibit an orthorhombic crystal structure and ferroelectricity [2]. Figure 5 presents XAS measurements at the Hf $L_3$ and Zr K absorption edges for thin films with different composition ratios [29].

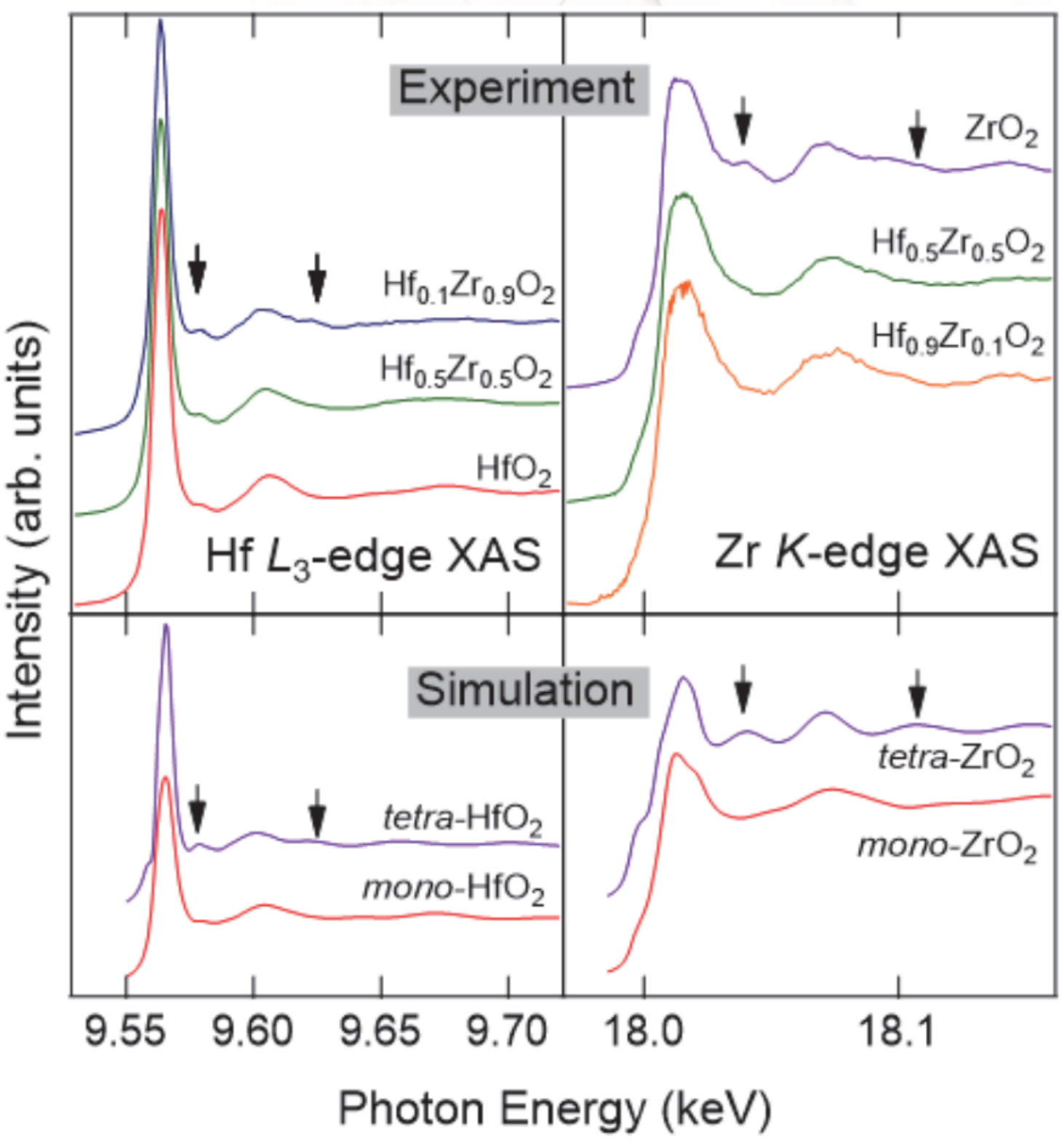

**Fig. 5** XAS spectra of the Hf–Zr–O system, reflecting the evolution of the crystal structure with changes in the Hf:Zr ratio. Reproduced from [12], based on [29]

Consider first the Hf $L_3$-edge. The electric-dipole selection rule (which permits changes in orbital angular momentum by only +1 or −1) allows transitions from the Hf $2p_{3/2}$ core level to *s* or *d* orbitals. Thus, the sharp low-energy peak reflects transitions into Hf 5*d* orbitals, whereas the higher-energy features reflect transitions into the continuum of *s*- and *d*-derived bands. As the Zr content increases, the features indicated by the arrows in the upper-left panel of Fig. 5 become more pronounced. Theoretical simulations predict that these features should appear when the local structure resembles that of the tetragonal phase. This indicates that Hf atoms in the sample with Hf:Zr = 1:9 have a local environment similar to that of the tetragonal phase.

Turning to the Zr K-edge, the spectrum reflects transitions from the Zr 1*s* core level into the *p*-derived continuum. Again, the arrow-marked features become more prominent at higher Zr concentrations, and theoretical simulations again associate them with the local structure of the tetragonal phase. Thus, as the Zr content increases, the local coordination environments around both Hf and Zr evolve consistently from monoclinic-like to tetragonal-like.

For ferroelectric $Hf_{0.5}Zr_{0.5}O_2$, however, analysis of the spectral line shapes suggests that the local environments of both Hf and Zr lie between those of the monoclinic and tetragonal phases, although they appear closer to the monoclinic environment. At first glance, this may seem inconsistent with the established orthorhombic crystal structure. It is important to remember that XAS probes the local coordination environment around Hf and Zr rather than the crystal structure as a whole. Although XAS is sensitive to local symmetry, it may be relatively insensitive to small changes in atomic positions. If the local structure of the orthorhombic phase differs only slightly from that of the tetragonal or monoclinic phase, the spectral distinctions may be insufficient to identify the orthorhombic phase unambiguously.

### 3.3 Morphotropic phase control in BNKT+BBN ferroelectrics

A second example is BNKT mixed with BBN. Figure 6 shows Ti $L_3$-edge XAS results for this ferroelectric system [24]. The experimental spectra reveal a slight change in the unoccupied electronic states upon adding BBN to BNKT, even though Ti is present only in BNKT. This clearly indicates that BNKT and BBN do not merely form a physical mixture but interact chemically. Because Ti in BNKT has a formal valence of +4, the Ti 3*d* states probed at the $L_3$-edge are nominally empty. The lower-energy feature corresponds to the triply degenerate orbital manifold commonly labeled $t_{2g}$ in cubic symmetry, whereas the higher-energy feature corresponds to the doubly degenerate $e_g$ manifold.

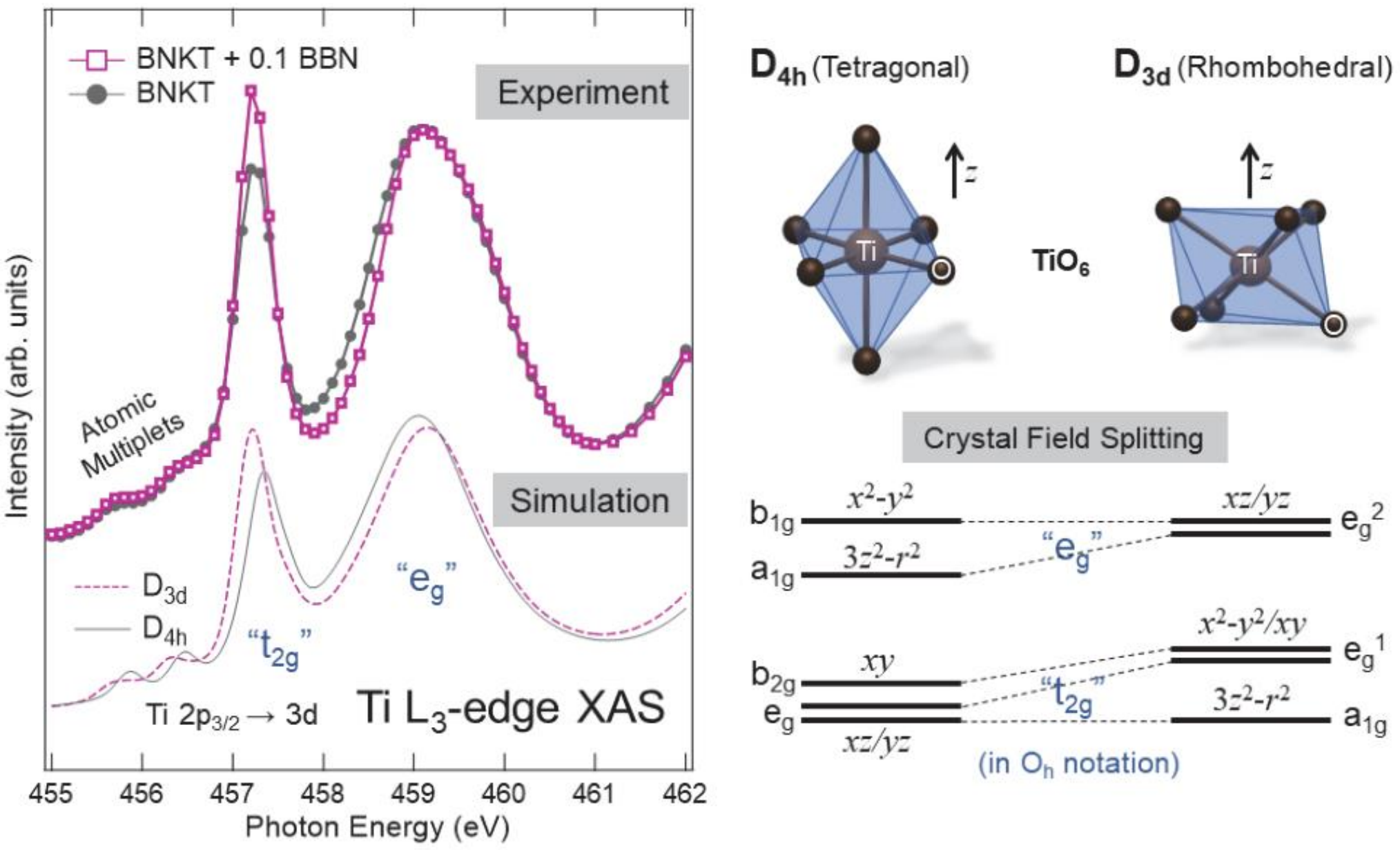

**Fig. 6** (left) XAS spectra of BNKT and BNKT+BBN with the simulated spectra reflecting the local structural evolution upon the tetragonal–rhombohedral morphotropic transition. (right) The relevant changes in the orbital state energies. Reproduced from [12], based on [24]

In the BBN-containing sample, the $t_{2g}$ peak becomes somewhat more intense, whereas the $e_g$ peak appears narrower. This behavior can be interpreted in terms of a change in the relative fractions of two principal ferroelectric local environments in BNKT: a tetragonal environment (point group $D_{4h}$) and a rhombohedral or trigonal environment (point group $D_{3d}$). The energy splittings of the Ti 3*d* orbitals differ slightly between these point groups. Theoretical simulations based on these differences suggest that the rhombohedral contribution increases in BNKT+BBN relative to that in BNKT.

Therefore, even at compositions near a phase boundary where two crystal structures coexist, XAS can detect changes in the coordination environment around a selected element if the local symmetries of the two phases differ sufficiently. In conventional XRD, the measured diffraction pattern alone does not readily separate the contributions of individual elements. Because XAS offers the important advantage of element specificity, combining XAS and XRD enables a more accurate structural analysis.

### 3.4 Observing ionic displacements in PTO nanotubes

The electric polarization of displacive ferroelectrics originates from relative displacements of cations and anions. Thus, if the ionic positions are accurately determined by Rietveld refinement of diffraction data, the ionic displacements associated with polarization can be observed experimentally. However, diffraction-based structural analysis is subject to substantial limitations when the sample does not have a uniform crystal structure or exhibits considerable disorder, as in amorphous thin films. By contrast, XAS is intrinsically a local structural probe and depends on short-range order rather than long-range crystallinity. In principle, therefore, it can be used to analyze ionic displacements without requiring a large, uniformly crystalline sample volume.

As an example, we introduce an XAS study of PTO ferroelectric nanotubes. The nanotubes have outer radii of several hundred nanometers, wall thicknesses of several tens of nanometers, and lengths of several micrometers. Focused X-rays were used to perform XAS measurements from the sidewall of the nanotubes.

Figure 7 presents the Ti $L_{3,2}$-edge XAS spectrum averaged over two spectra measured with X-ray polarizations parallel and perpendicular to the nanotube’s longitudinal axis. Although the overall line shape resembles that of $TiO_2$, it exhibits polarization dependence. To understand these spectral features, it is necessary to examine how distortions of a $TiO_6$ octahedral cluster, consisting of a Ti atom and its six surrounding oxygen atoms, modify the electronic structure. A schematic illustration of the octahedral coordination environment and its distortion caused by displacement of the $Ti^{4+}$ ion is shown at the top of Fig. 7.

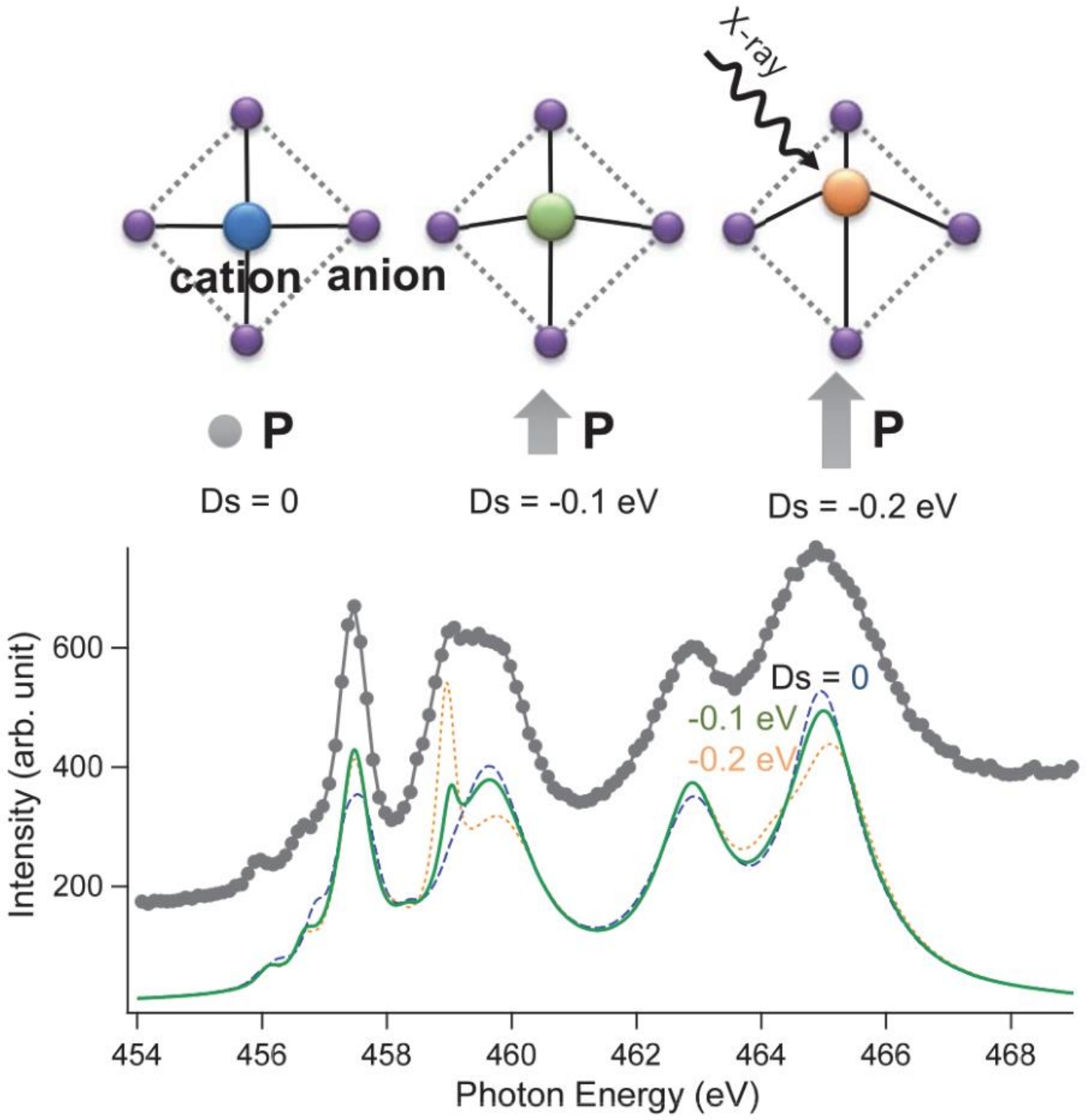

**Fig. 7** (top) Schematics of the ferroelectric polarizations and corresponding atomic displacements. (bottom) An experimental Ti $L_{3,2}$-edge XAS spectrum of a PTO nanotube and the simulated spectra for various Ds values. Reproduced from [12]

For convenience, let the direction of Ti displacement define the $z$-axis. Breaking the mirror symmetry between the upper and lower directions changes the point-group symmetry of the cluster from $O_h$ to $C_{4v}$, thereby modifying the Ti $3d$ orbital energies. In particular, orbitals oriented along the $z$ direction ($3z^2-r^2$, $xz$, and $yz$) approach the oxygen anion on one side, increasing their energies through Coulomb repulsion. This increase outweighs the decrease in energy caused by moving away from the oxygen anion on the opposite side, resulting in a net increase in orbital energy. Conversely, orbitals oriented perpendicular to the $z$-axis ($x^2-y^2$ and $xy$) move slightly farther away from the in-plane oxygen anions, lowering their energies.

Among the crystal-field parameters describing the effect of oxygen coordination, Ds is particularly useful for representing this anisotropy. The orbital energy shifts associated with Ds are +2Ds for $x^2-y^2$, −2Ds for $3z^2-r^2$, +2Ds for $xy$, and −Ds for $xz$ and $yz$. For the $z$-directed ionic displacement described above, Ds is negative. Simulated XAS spectra calculated for different values of Ds show the best agreement with the experimental data at approximately Ds = −0.1 eV. This agreement makes it possible to identify the orbital energy changes associated with ferroelectric ionic displacement.

As demonstrated by the preceding examples, XAS is a highly promising experimental tool for probing ionic displacements in ferroelectric materials. Although identifying local structures associated with ferroelectricity is relatively straightforward, further case studies are needed to develop a comprehensive understanding of how ionic displacements in real space quantitatively affect the electronic energy levels. While studies of local structures in ferroelectric materials using X-ray spectroscopy have yet to attract widespread attention, they represent fundamental research essential for understanding the structural aspects of ferroelectric polarization. Therefore, substantial progress can be anticipated in this field if sustained and systematic investigations are supported over an extended period.

## 4. Synthesis and surface engineering of highly efficient halide perovskite nanocrystals

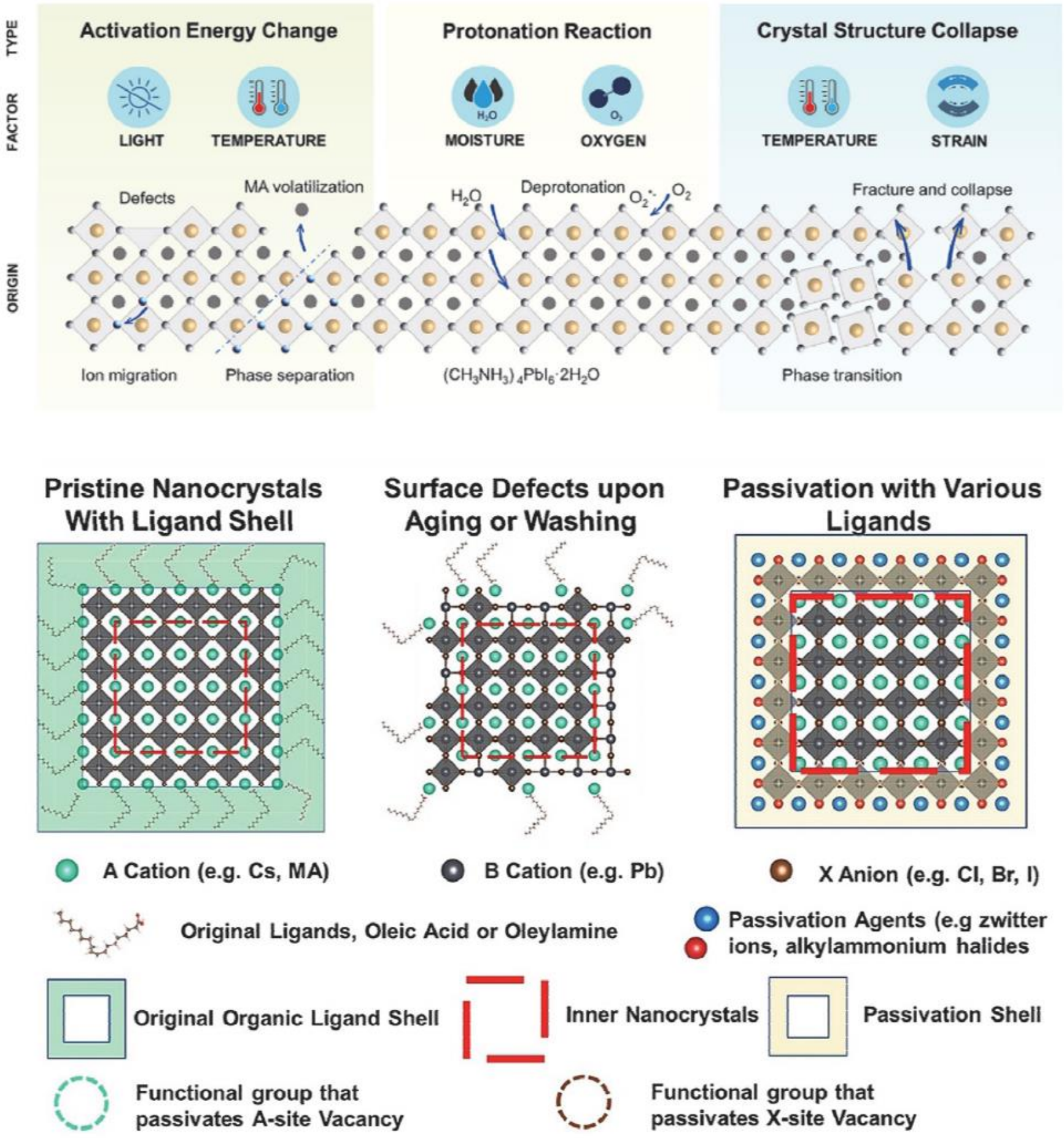

**Fig. 8** Representative degradation pathways in halide perovskites (upper panel) and surface-defect formation following changes in the ligand shell of nanocrystals (lower panel). Adapted from the presentation in [13], based on [31, 32]

Halide perovskites commonly adopt an $ABX_3$ framework, where A is a monovalent cation such as $Cs^+$, formamidinium ($FA^+$), or methylammonium ($MA^+$); B is a divalent metal cation such as $Pb^{2+}$ or $Sn^{2+}$; and X is a halide anion. Their nanocrystals combine strong optical absorption, narrow emission linewidths, and composition-dependent bandgaps with solution processability [30]. These properties support their applications in light-emitting diodes, displays, and photodetectors. Furthermore, their solution processability suggests their potential for incorporating optically active nanocrystals into preformed nanotube- and fiber-based architectures, although the compatibility of these materials and their interfaces requires further investigation.

High optical efficiency is sensitive to both crystal growth and surface chemistry. Precursor ratios, reaction temperature, reaction time, and ligands affect nucleation and growth, and halide vacancies, undercoordinated atoms, and ligand loss can create nonradiative recombination pathways. The ionic lattice is also susceptible to changes under light, heat, and moisture [31, 32]. Figure 8 summarizes the representative degradation pathways and surface defect formations. Therefore, effective preparation requires control over the initial nanocrystal structure and the subsequent evolution of its surfaces and interfaces.

## 4.1 Growth kinetics and ligand-mediated synthesis

### 4.1.1 Effects of precursor composition, reaction temperature, and reaction time

The formation of colloidal nanocrystals can be described in terms of nucleation, growth, and Ostwald ripening under suitable conditions. Nuclei are formed when the concentration of the reactive species reaches sufficient supersaturation. The residual precursors and intermediates then supply the materials to the surfaces. The subtle changes in nucleation and growth processes can influence the mean size, size distribution, shape, and crystal phase. Halide perovskite formation can be rapid because of the high reactivity of the ionic precursors, making the control of these stages particularly important.

Ligands influence both the precursor reactivity and the surface energy of the growing crystals. Therefore, changes in precursor concentration, precursor-to-ligand ratio, and reaction time can produce different growth pathways. In $CsPbBr_3$, tuning of the precursor-to-ligand ratio and reaction duration has evolved from nanocubes to nanowires, nanosheets, and larger crystals [33]. A higher precursor-to-ligand ratio accelerated growth and shape conversion under the conditions studied. The observed photoluminescence (PL) redshift and linewidth variations are consistent with changes in quantum confinement, particle size distribution, and dimensionality, potentially accompanied by particle coalescence during crystal growth. Figure 9 summarizes the reaction-dependent pathways.

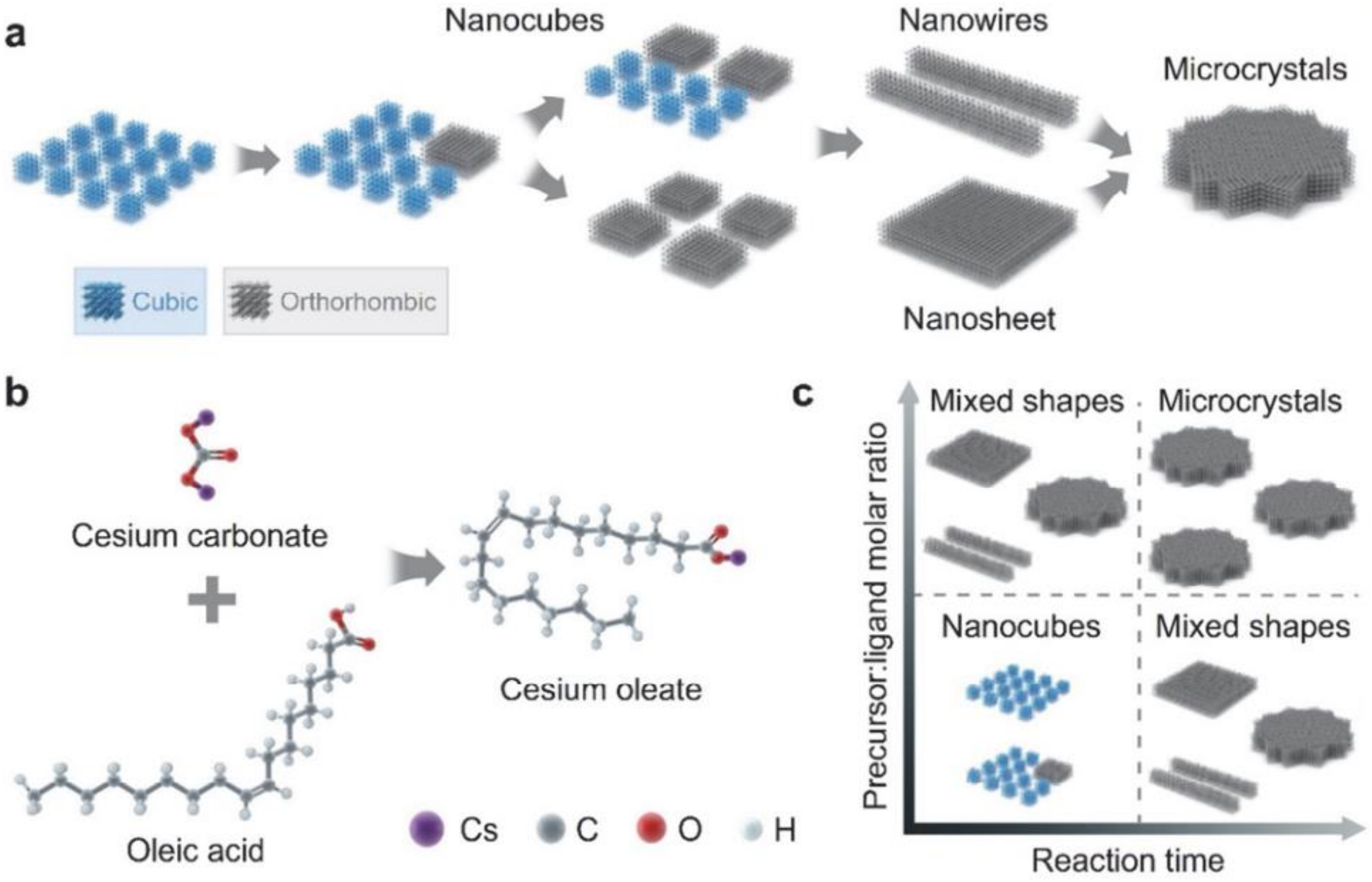

**Fig. 9** Reaction-controlled shape evolution of $CsPbBr_3$. (a) Morphologies at different reaction times. (b) Cesium carbonate, oleic acid, and cesium oleate and the precursor reaction scheme. (c) Shape evolution as a function of precursor-to-ligand ratio and reaction time. Adapted from the presentation in [13], based on [33]

Precursor stoichiometry affects the surface composition. In a Cs–Pb–Br system, increasing the $PbBr_2$ fraction reduced the mean $CsPbBr_3$ nanocrystal size from approximately 18.6 to 7.6 nm and produced Pb- and Br-rich surface conditions. The photoluminescence quantum yield (PLQY) increased from 43.5 to 89.6% as the Pb/Cs ratio increased [34]. These results are associated with the reduced charge trapping at the passivated surface. Thus, a precursor change can simultaneously modify the growth kinetics and surface properties.

Reaction temperature provides another means of controlling anisotropic growth. For $CsPb(Br/Cl)_3$ nanocrystals, synthesis at 120 °C favored nanoplatelets, consistent with selective growth inhibition by surface-bound oleylammonium species. At reaction temperatures of 160 °C and above, the influence of facet-selective ligand interactions may become less pronounced, facilitating more isotropic crystal growth and promoting the formation of nanocubes [35]. Mean cube sizes of approximately 8.7, 10.2, and 11.2 nm were reported at 160, 180, and 200 °C, respectively. The microscopic images and size distributions shown in Fig. 10 illustrate this temperature-dependent evolution. Therefore, the relevant design objective is not only to select the size, but also to control the morphology, surface composition, and defect density within a reproducible reaction window.

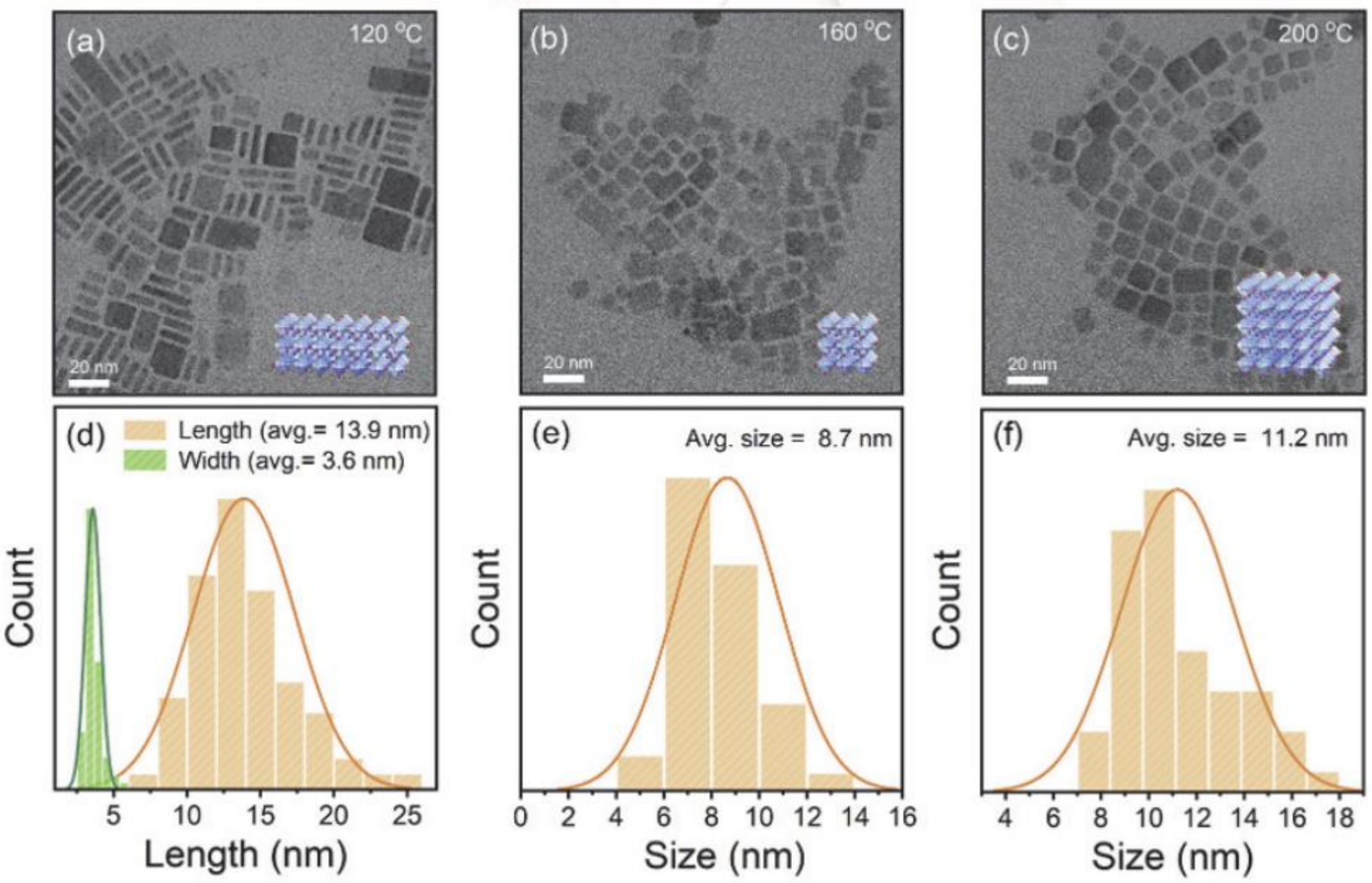

**Fig. 10** Temperature-dependent growth of $CsPb(Br/Cl)_3$ nanocrystals. (a–c) TEM images of samples synthesized at 120, 160, and 200 °C. (d–f) Corresponding size distributions. Adapted from the presentation in [13], based on [35]

### 4.1.2 Ligand binding and chain-length effects

Carboxylic acid- and amine-derived ligands stabilize colloidal nanocrystals and regulate their growth by interacting with the precursors and crystal facets. Dynamic adsorption and desorption change the number of accessible growth sites, whereas facet-selective binding favors anisotropic structures. In the ligand system examined by Pan et al., nuclear magnetic resonance and infrared measurements identified carboxylate- and ammonium-containing surface species on $CsPbBr_3$ [36]. The acid-derived ligands were associated with a comparatively strong binding to surface Pb, whereas the ammonium species interacted with surface Br and were more readily removed during polar solvent washing.

At 170 °C, reducing the carboxylic acid chain length from C18 to C6 increased the mean nanocrystal size from approximately 7.1 to 13 nm. Shortening the amine chain favors nanoplatelet formation, with shorter amines producing thinner platelets [36]. These observations illustrate how ligand chemistry can control size and dimensionality through different mechanisms. These trends apply to the particular precursor and ligand equilibria studied, and should be evaluated together with the concentration, temperature, and purification conditions.

## 4.2 Surface defect control through post-synthesis treatment

### 4.2.1 Metal-halide treatments

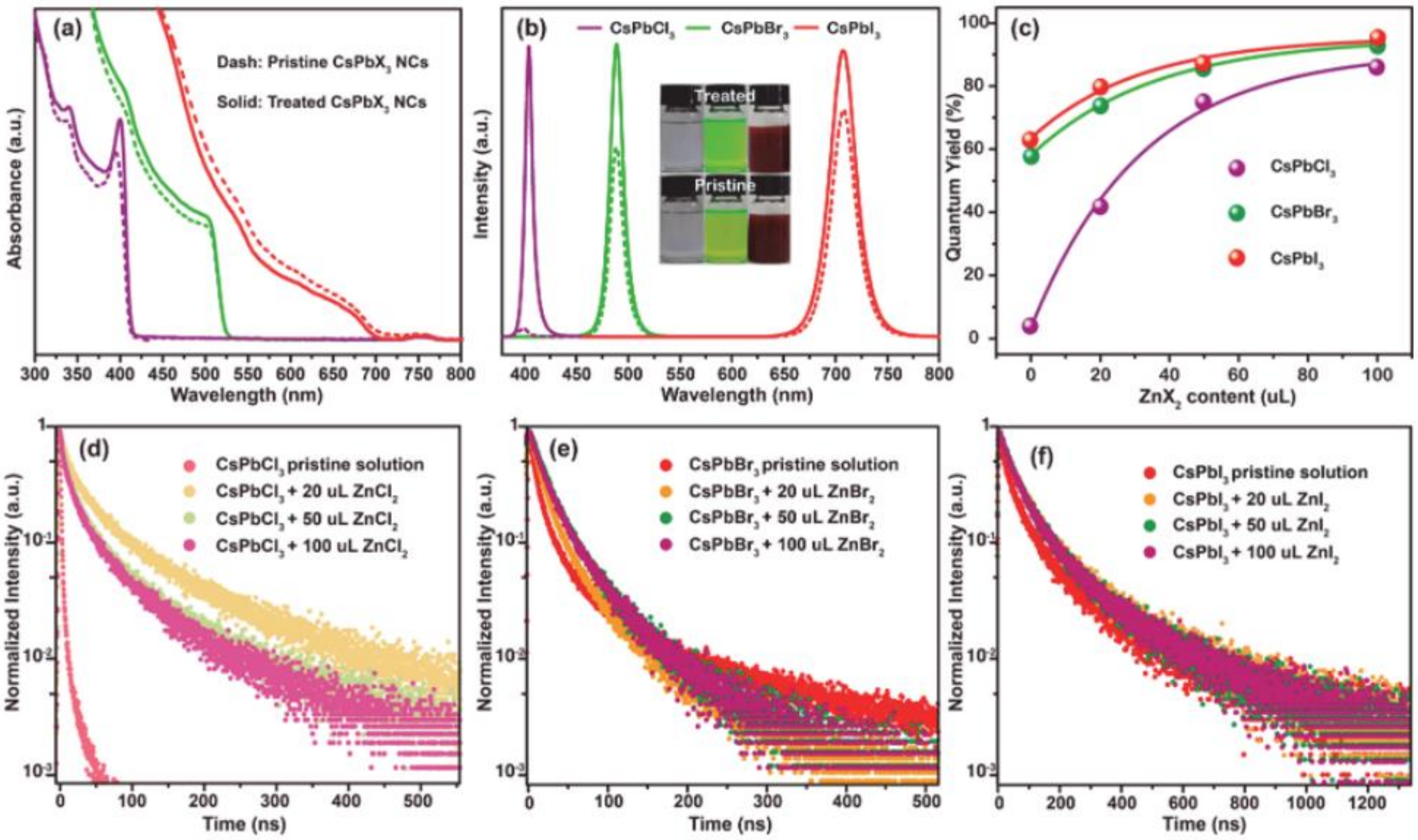

**Fig. 11** Optical properties of pristine and $ZnX_2$-treated $CsPbX_3$ quantum dots. (a) Absorption and (b) PL spectra. Dashed and solid curves represent pristine and treated samples, respectively. Photographs compare the dispersions. (c) PLQY as a function of $ZnX_2$ addition. (d–f) PL decay curves for $CsPbCl_3$, $CsPbBr_3$, and $CsPbI_3$ at different treatment levels. Adapted from the presentation in [13], based on [37]

Even well-crystallized nanocrystals can lose ligands or develop surface defects during purification and storage. Post-synthesis treatment provides a method for modifying the surface after the formation of the nanocrystals. Metal halides, such as $ZnX_2$ and $SnX_2$, supply halide anions together with metal cations that can participate in surface reconstruction. Under suitable conditions, the halide supply and coordination of undercoordinated surface species reduce carrier trapping and nonradiative recombination.

The treatment of $CsPbX_3$ nanocrystals with $ZnX_2$ in hexane increased the PLQYs from 4 to 86% for $CsPbCl_3$, 58 to 93% for $CsPbBr_3$, and 63 to 95% for $CsPbI_3$ [37]. Figure 11 shows a comparison of the absorption, emission, PLQY, and time-resolved

PL spectra before and after treatment. These results are attributed to the removal or passivation of surface traps. The $SnBr_2$ treatment increased the PLQY of $CsPbBr_3$ from 73 to 94%, with improvements in the PL lifetime and long-term stability. These improvements were linked to the complementary passivation of defects associated with cation and halide vacancies at the nanocrystal surface [38].

The treatment concentration, duration, and solvent environment must be selected to preserve the desired nanocrystal structure. Excessive exposure can change surface stoichiometry, promote ion exchange, or generate additional phases. Therefore, the absorption and PL spectra, PLQY, time-resolved emissions, and compositional measurements should be interpreted together. An increase in PL alone does not distinguish surface passivation from changes in crystal composition or size.

### 4.2.2 Ligand exchange and partial ligand removal

Ligand exchange can modify the surface coordination, defect density, interparticle separation, and charge transfer. For example, didodecyldimethylammonium bromide (DDAB) has been used to passivate $CsPbBr_3$ nanocrystals while inducing facet-dependent shape changes [39]. Figure 12 shows the proposed binding and surface etching processes. This example shows that post-synthesis ligand treatment can alter the crystal morphology and remove surface traps.

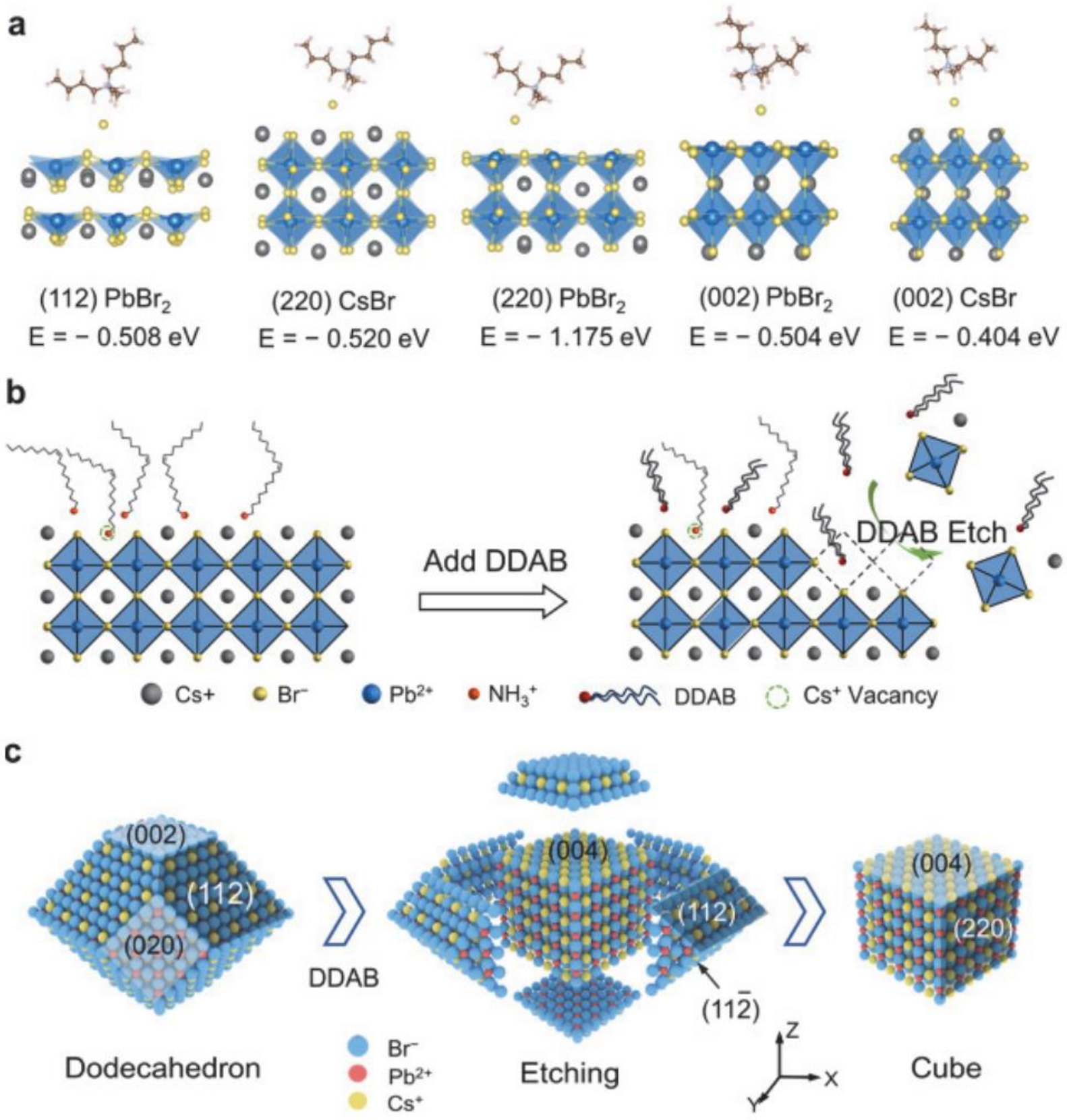

**Fig. 12** DDAB-induced surface modification of $CsPbBr_3$ nanocrystals. (a) Binding energies for different facets. (b) Schematic of the surface-etching effect. (c) Proposed nanocrystal decomposition model. Adapted from the presentation in [13], based on [39]

Small anionic ligands provide another route for passivating the exposed metal sites. Thiocyanate ($SCN^-$) resurfacing of $CsPbBr_3$ was reported to reduce surface defects and increase the calculated $Br^-$ migration barrier from 0.21 eV to 0.31–0.44 eV [40]. The PLQY of the nanocrystal film increased from 65 to 82%, accompanied by improved light-emitting device efficiency and operational stability. Multidentate ligands can further strengthen the surface binding. An L-cysteine-derived polymerizable surfactant ligand, NOSVC, increased the PLQY from 45.1 to 91.8% and improved the resistance to polar solvents, heat, ultraviolet exposure, and humidity [41].

Despite improving the surface passivation, excessive DDAB ligand coverage can hinder charge transport by increasing the separation between adjacent nanocrystals. Oleyl phosphonic acid (OLPA) was employed to selectively remove a fraction of surface-bound DDAB ligands from $CsPbBr_3$ nanocrystals, thereby enhancing charge transport while maintaining a high PLQY [42]. Fig. 13 shows the OLPA-mediated partial removal of the DDAB ligands and the resulting changes in the optical and structural properties of the $CsPbBr_3$ nanocrystals. These findings highlight the importance of balancing surface-defect passivation and interparticle charge transport, rather than simply maximizing ligand coverage.

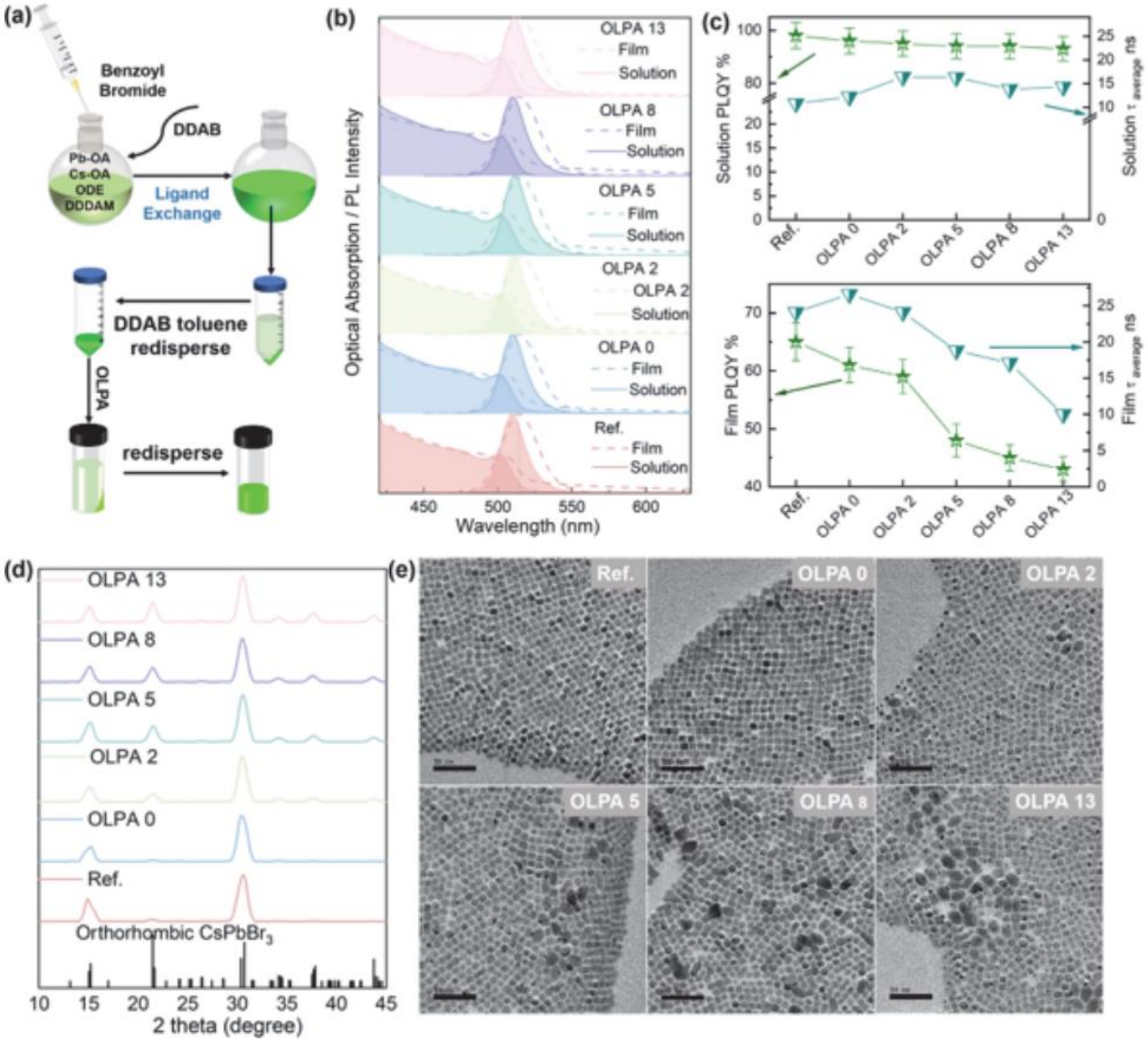

**Fig. 13** OLPA-mediated partial removal of surface DDAB ligands from $CsPbBr_3$ nanocrystals. (a) Schematic illustration of the preparation of DDAB-treated $CsPbBr_3$ nanocrystals and subsequent OLPA treatment. (b) UV–vis absorption and steady-state PL spectra of nanocrystal dispersions and films. OLPA 0 represents the control sample washed with ethyl acetate without OLPA addition. (c) PLQY and average PL lifetime of nanocrystal dispersions (top) and films (bottom). (d) XRD patterns of nanocrystal films. (e) TEM images (scale bars: 50 nm) [42]

### 4.3 Compositional control of emission and stability

### 4.3.1 Metal ion doping and alloying

Introducing metal ions into halide perovskite nanocrystals can change the lattice parameters, local coordination, defect formation, and excited-state dynamics. The mechanism depends on the ion and its incorporation sites. $Mn^{2+}$ can partially substitute $Pb^{2+}$ in $CsPbCl_3$ and mixed-halide $CsPb(Cl/Br)_3$. Energy transfer from host excitons to $Mn^{2+}$ then produces orange dopant emission associated with the internal $^4T_1 \rightarrow {}^6A_1$ transition, in addition to host band-edge emission [43]. Electron paramagnetic resonance (EPR) and structural measurements support substitutional incorporation into the studied systems. Figure 14 shows the absorption, emission, and decay characteristics of Mn-doped nanocrystals.

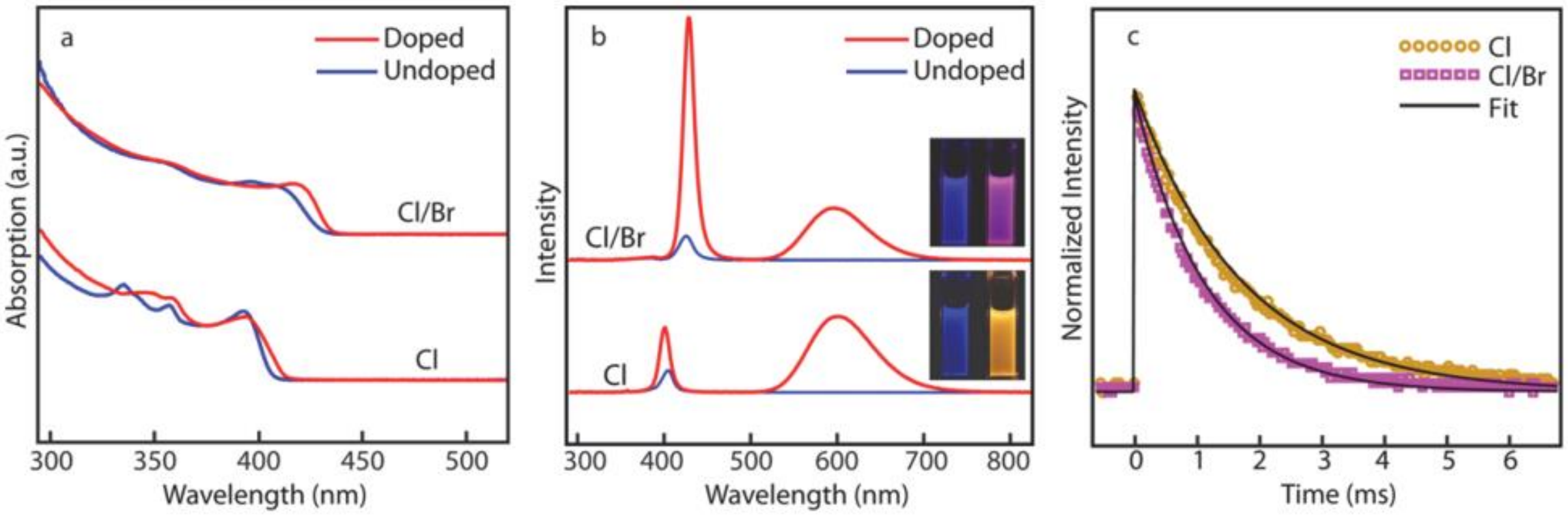

**Fig. 14** Exciton-to-dopant energy transfer in Mn-doped cesium lead-halide nanocrystals. (a) Absorption spectra. (b) PL spectra of doped and undoped $CsPbCl_3$ and $CsPb(Cl/Br)_3$, with photographs under ultraviolet excitation. (c) Mn-emission decay curves and single-exponential fits. Adapted from the presentation in [13], based on [43]

Doping does not always introduce a separate emission center. $Zn^{2+}$ and $Cu^{2+}$ can modify the local distortion and defect energetics, thereby influencing nonradiative recombination and phase stability. $Zn^{2+}$ incorporation into $CsPbCl_3$ has been associated with reduced halide-vacancy-related losses and local octahedral distortion, with reported PLQYs above 85% [44]. $Cu^{2+}$-doped $CsPbI_3$ showed improved stability in the photoactive black phase, and the doped films retained red emission for approximately 35 days in air [45]. These examples illustrate the distinct roles of dopants in creating new radiative pathways and stabilizing existing host emissions.

The dopant concentration must be optimized because closer dopant spacing can introduce competing energy transfer and quenching pathways. In $Mn^{2+}$-doped $CsPbCl_3$, a PLQY of approximately 60% was obtained near a Mn concentration of 3 ± 1%, whereas higher concentrations led to concentration quenching [46]. For larger substitution fractions, an alloy description is more appropriate than dilute doping. $CsPb_{0.64}Zn_{0.36}I_3$ nanocrystals, for example, were reported to retain the target phase and reach a PLQY of 98.5% [47]. Establishing the mechanism requires determining the incorporation sites, composition, lattice changes, and carrier dynamics, rather than relying only on the detection of the added element.

### 4.3.2 Mixed A-site cations

Mixing $Cs^+$, $FA^+$, and $MA^+$ at the A site provides another route for tuning optical properties and phase stability. Although A-site states generally do not dominate the band edges of lead-halide perovskites, the cation size and interactions with the inorganic framework affect the octahedral tilting, Pb–X–Pb bond angles, and structural stability. These changes can modify the bandgap without altering the nominal halide composition.

A-site cation exchange in $Cs_{1-x}FA_xPbI_3$ produced a broad compositional range between $CsPbI_3$ and $FAPbI_3$ and continuously tunable emission over approximately 650–800 nm [48]. Figure 15 illustrates this dependence. The exchange between $CsPbBr_3$ and $FAPbBr_3$ similarly shifted the PL peak to approximately 516–534 nm. Binary Cs–FA and Cs–MA compositions and ternary Cs–FA–MA nanocrystals were also obtained through cation cross-exchange [49]. These results demonstrate the use of A-site composition to change the lattice and optical responses while retaining the halide framework.

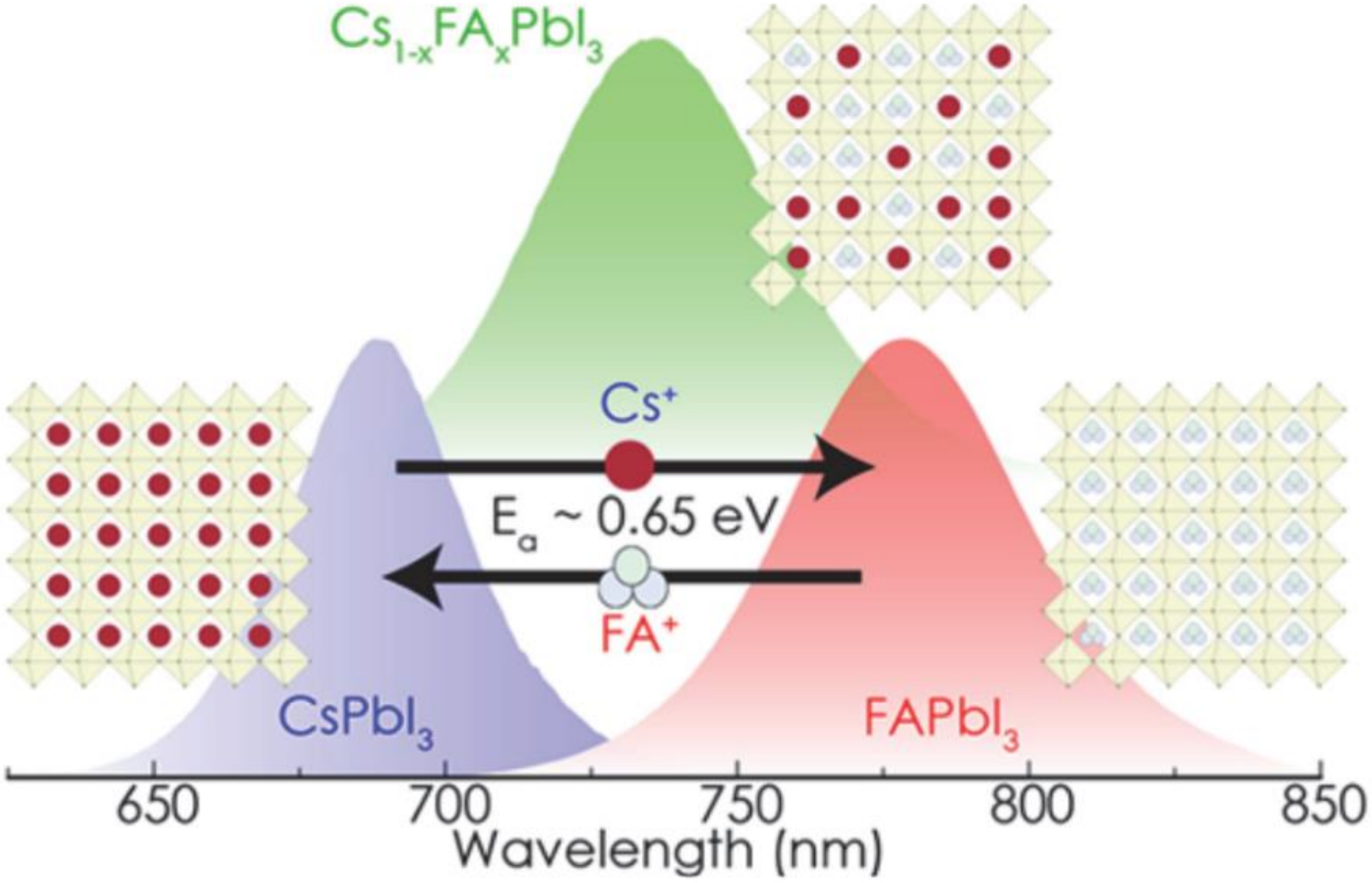

**Fig. 15** Tuning the emission wavelength of $APbI_3$ perovskite nanocrystals through A-site cation composition. Adapted from the presentation in [13], based on [48]

A-site mixing can improve resilience to surface defect formation. Replacing approximately 15% of $Cs^+$ with $FA^+$ or $MA^+$ suppressed the PLQY loss during repeated purification with polar antisolvents [50]. FA-containing Cs–FA nanocrystals reached a PLQY of approximately 80% and retained high emission efficiency after purification. The improved surface stability may arise from composition-dependent changes in defect formation energetics and local interactions between the organic A-site cations and the inorganic framework. Composition-dependent thermal and environmental behaviors must still be evaluated. XRD, absorption, PL, and lifetime measurements should be combined with illumination, heat, and moisture tests when selecting mixed-cation compositions.

## 4.4 Core/shell structures and encapsulation

### 4.4.1 Inorganic shells

Surface protection can be achieved by surrounding nanocrystals with an inorganic shell or embedding them in a protective matrix. $SiO_2$ offers a wide bandgap and chemically stable barrier that can reduce direct contact with water and oxygen. In a $CsPbBr_3/SiO_2$ system, silica coating improved the stability under humid conditions and the resistance to ultrasonic treatment in water [51]. Figure 16 shows the time-dependent formation and optical characterization of core–shell particles.

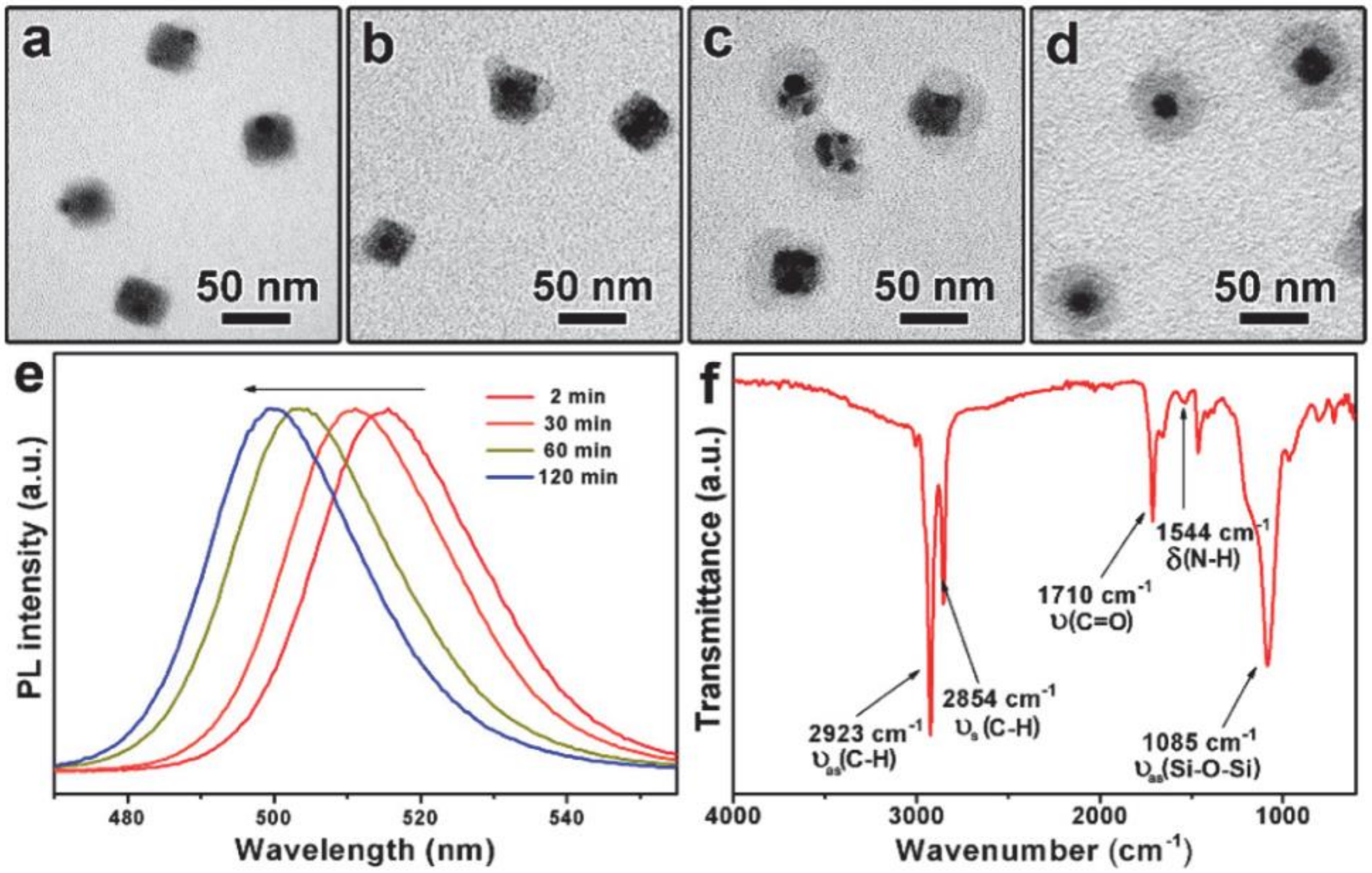

**Fig. 16** Formation of $CsPbBr_3/SiO_2$ core–shell particles. TEM images after reaction times of (a) 2, (b) 30, (c) 60, and (d) 120 min. (e) Corresponding PL spectra. (f) Fourier-transform infrared spectrum of the core–shell particles. Adapted from the presentation in [13], based on [51]

Protection depends on shell continuity, thickness, permeability, and interface quality. A thin or porous shell may allow polar solvents and ions to reach the core, whereas additional silica growth can improve the resistance to solvent exposure and illumination. The coating process must be compatible with the sensitive ionic core. Water, polar solvents, and hydrolysis reactions used during oxide formation can damage nanocrystals if their rates and concentrations are not controlled.

$TiO_2$ can contribute to the interfacial electronic functionality and environmental protection. $CsPbBr_3/TiO_2$ core–shell nanocrystals have been reported to remain stable in water for more than three months while suppressing photodegradation and halide exchange [52]. Their band alignment facilitates the separation and transfer of photoexcited electrons, supporting their photoelectrochemical activity. This is useful for carrier extraction; however, light-emitting applications require competing recombination pathways. TEM and elemental mapping, together with PLQY and time-resolved PL, help establish whether a shell protects the core, passivates defects, or changes the charge-transfer dynamics.

### 4.4.2 Polymer matrices

Polymer encapsulation provides a low-temperature route to stabilize perovskite nanocrystals in films and flexible composites. Poly(methylmethacrylate) (PMMA) and poly(dimethylsiloxane) (PDMS) can reduce particle aggregation and modify the access of water and oxygen to nanocrystal surfaces. Their optical transparency and compatibility with solution deposition support emissive layers, color-conversion structures, and flexible optical devices.

For $CsPbBr_3$, PMMA adsorption was associated with reduced surface energy, aggregation, and environmental exposure. Improved stability during ultraviolet illumination and low-temperature storage have been reported, together with reduced interparticle energy transfer and improved film uniformity [53]. Figure 17 shows a comparison of the optical and stability measurements and illustrates the proposed protective role. The $CsPbBr_3$@PDMS microspheres prepared via emulsification exhibited improved environmental stability and retained their luminescence properties under aqueous conditions. The $CsPbBr_3$@PDMS microspheres maintained approximately 80% of their initial PL intensity after three days of water immersion [54].

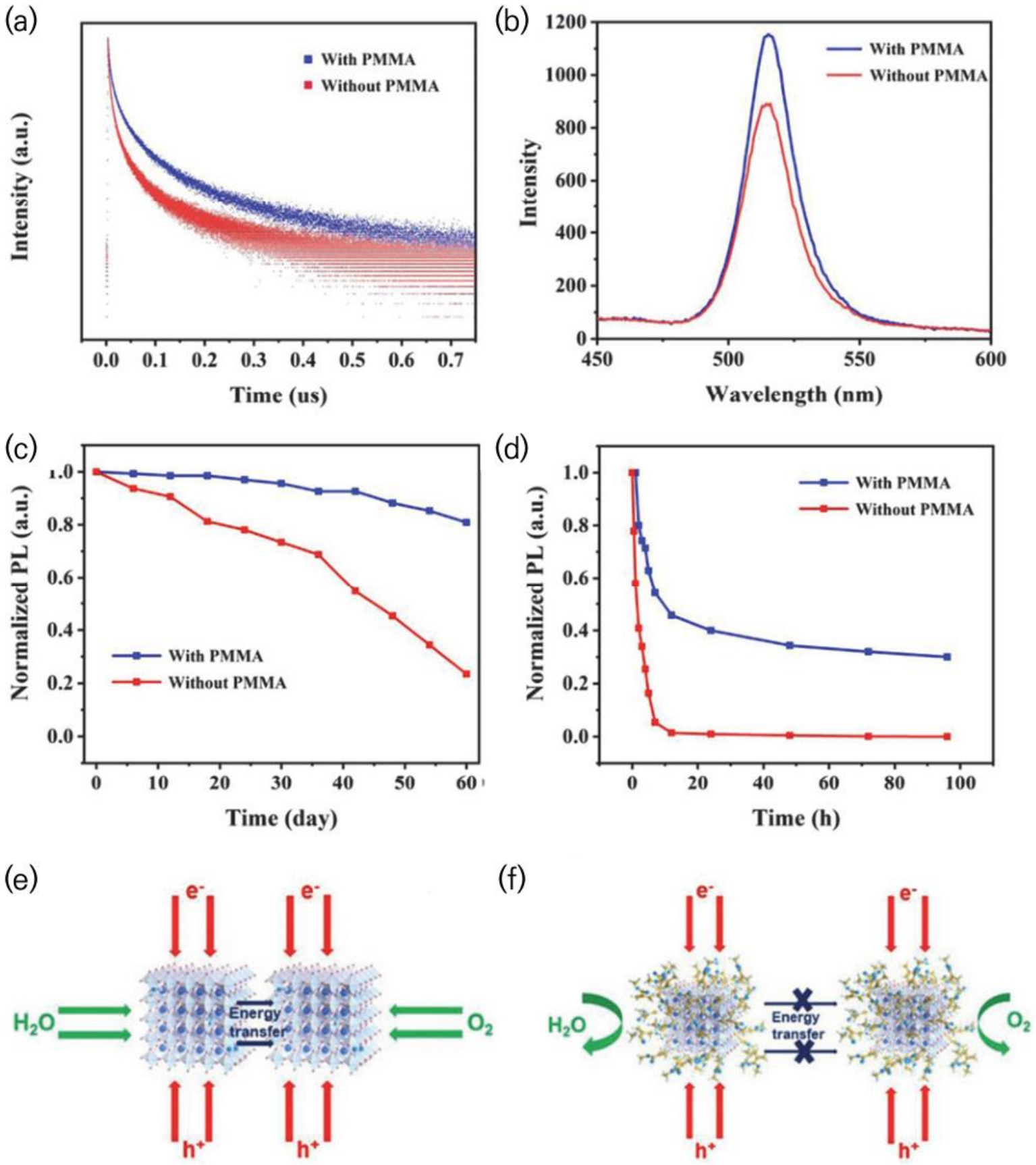

**Fig. 17** PMMA protection of $CsPbBr_3$ nanocrystals. (a) Time-resolved PL under pulsed 405 nm excitation. (b) Film PL spectra. (c) PLQY of dispersions stored at 0 °C for 60 days. (d) PLQY of films exposed to ultraviolet light at room temperature for 96 h. (e, f) Schematics comparing environmental exposure and energy transfer without and with PMMA. Adapted from the presentation in [13], based on [53]

The polymer fraction and nanocrystal distribution must match the intended application. Excessive matrix content can reduce the electrical connectivity or introduce optical scattering, and a hydrophobic polymer is not necessarily impermeable to water vapor or oxygen. Therefore, optimization involves dispersion, permeability, transparency, mechanical compliance, and interface quality. Increasing the amount of encapsulant alone does not ensure optimal optical or device performance.

## 4.5 Laser-Induced photo-brightening

Illumination can actively modify the nanocrystal surfaces and provide an excitation source for optical measurements. Depending on the intensity, duration, atmosphere, and composition, photogenerated carriers can alter the interactions between surface ions and adsorbed molecules. Under suitable conditions, reduced trap-assisted recombination produces photobrightening. Under severe exposure, ligand loss, aggregation, ripening, and decomposition can cause photodarkening.

$PbBr_2$-rich Cs–Pb–Br nanocrystals exhibited an approximately 40% increase in PL intensity after moderate laser exposure [34]. Brightening occurred in air, whereas PL decreased continuously under vacuum, indicating the role of the ambient atmosphere. The proposed mechanism involves adsorbed $O_2$, which reduces the influence of Br-vacancy-related surface traps. Figure 18 summarizes the synthesis and the proposed oxygen-assisted processes. In this interpretation, the increase in PL primarily reflects the suppression of nonradiative loss rather than the formation of a new emissive center.

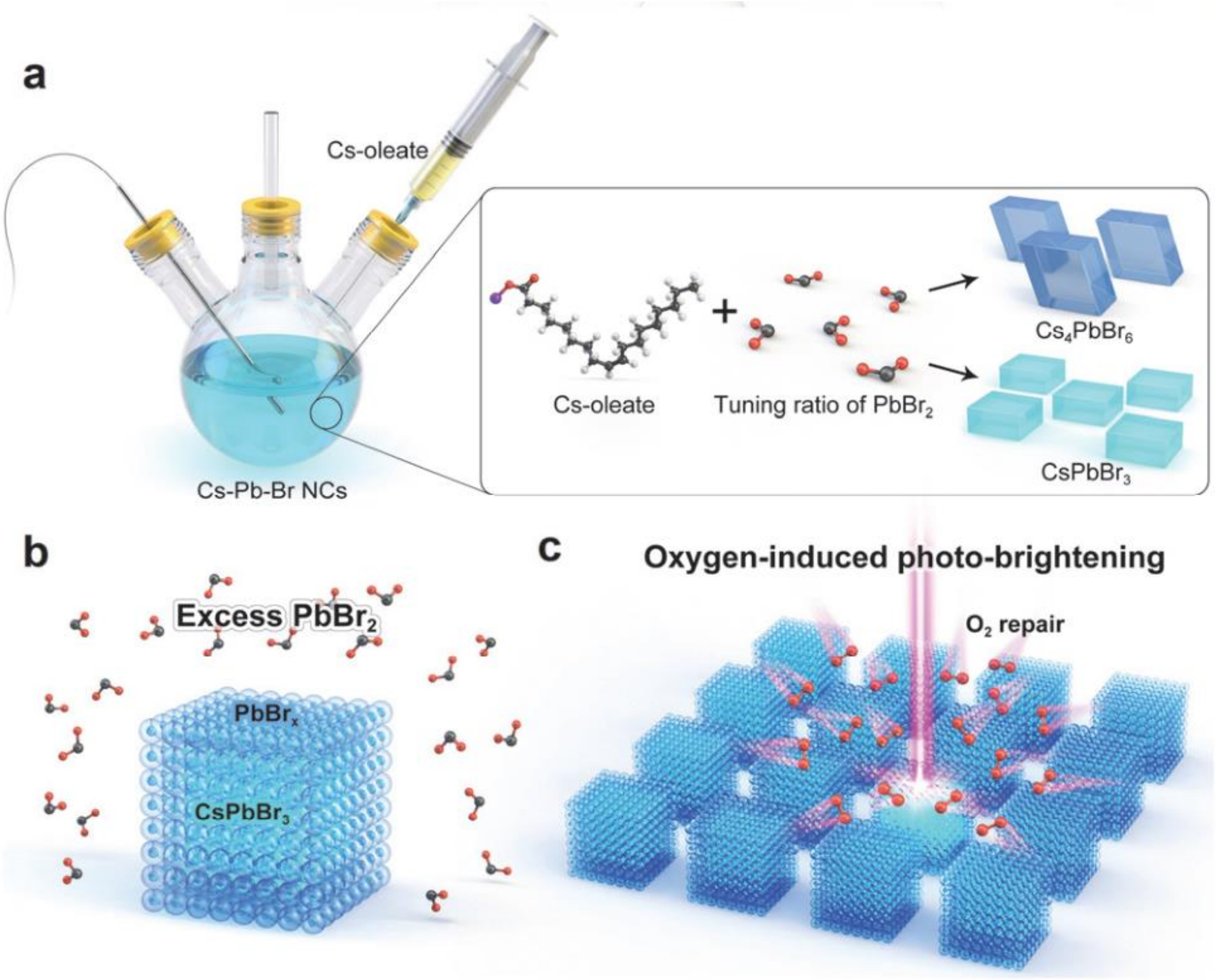

**Fig. 18** Proposed oxygen-assisted photo-brightening in $PbBr_2$-rich Cs–Pb–Br nanocrystals. (a) Hot-injection synthesis of $Cs_4PbBr_6$ and $CsPbBr_3$ nanocrystals. (b) $CsPbBr_3$ nanocrystals with $PbBr_x$-related surface species arising from excess $PbBr_2$. (c) Oxygen-associated surface passivation under illumination. Adapted from the presentation in [13], based on [34]

The extent to which PL intensity increases or decreases during illumination also depends on the initial surface composition of the nanocrystals. The $PbBr_2$-rich samples showed reduced trapping and less illumination-induced degradation than the $PbBr_2$-poor samples. Joint analysis of PLQY and time-resolved PL associated with increasing Pb/Cs ratio and lower nonradiative recombination rates [34]. Careful control of the excitation density and exposure time is required to separate beneficial surface modifications from photochemical or photothermal damage. Therefore, time-dependent emissions should be examined together with structural and compositional changes. The spatial selectivity of the illumination could further support local optical patterning, provided that the stability of the modified regions was established.

## 4.6 Integration of synthesis and interface control

Efficient and stable perovskite nanocrystals require the coordinated control of growth, composition, surfaces, and interfaces. The precursor and ligand chemistry determine the starting size and morphology. Metal-halide and ligand treatments reduce surface losses, and doping and cation mixing modify electronic states and structural stability. Inorganic shells and polymer matrices protect the material and can alter the charge transfer. Controlled illumination provides an additional route for modifying surface recombination. The appropriate combination depends on whether the nanocrystals will serve as emitters, absorbers, charge-transfer components, or functional coatings.

The integration of halide perovskite nanocrystals with ferroelectric nanotubes provides an opportunity to investigate interfacial interactions between optically active semiconductors and polarized oxide materials. Ferroelectric polarization may influence the local electrostatic potentials and modify the carrier separation and recombination processes in adjacent perovskite nanocrystals. However, such effects should be regarded as potential functionalities rather than experimentally established properties of the proposed hybrid structures. Correlated analyses using steady-state and time-resolved photoluminescence, Kelvin probe force microscopy, X-ray photoelectron spectroscopy, and polarization-dependent electrical measurements can provide insights into the influence of ferroelectric polarization on interfacial charge dynamics. Furthermore, the thermal and chemical compatibility of the nanocrystal deposition processes, ligand-mediated interfacial separation, and environmental stability should be carefully considered to realize reliable hybrid structures for flexible and wearable optoelectronic applications.

# 5 Solution-processed fiber-shaped wearable electronics

Conventional electronic devices have achieved high performance and integration density mainly on planar substrates. However, their ability to accommodate repeated mechanical deformation is limited in wearable environments involving prolonged contact with the body. Because skin and clothing continuously bend, stretch, and twist, next-generation wearable electronics need to extend beyond fabrication on flexible substrates toward structures that conform naturally to body movements and integrate into textiles [55]. Fiber-shaped electronic devices offer a practical approach to these requirements. Fibers are lightweight and flexible, and weaving or knitting can assemble them into large-area textiles. If the fibers themselves serve as electrodes or functional devices, electronic functions can be incorporated directly into the textile structure, allowing clothing itself to become an electronic platform (Fig. 19) [56]. Such electronic textiles have potential applications in physiological signal monitoring, environmental sensing, healthcare, and other wearable systems.

To realize these textile systems, fabrication processes must form uniform functional layers on fiber surfaces while maintaining stability under repeated mechanical deformation. In solution processing, functional materials are prepared as solutions, dispersions, or inks and deposited onto fibers by techniques such as dip coating and spray coating. Functional fibers can also be produced directly by electrospinning. These approaches allow a wide range of materials, including semiconductors, conducting polymers, piezoelectric materials, metal oxides, and nanoparticle composites, to be processed at relatively low temperatures. They are therefore compatible with many fiber fabrication processes and offer potential for continuous manufacturing [57].

Building on these processing approaches, fiber-shaped electronics are being developed to perform functions spanning energy harvesting, storage, and utilization. Solar cells, piezoelectric devices, and other ambient energy harvesters can generate electrical power, which can be stored in batteries or supercapacitors. These components can then be combined with sensors and light-emitting devices to form an integrated wearable system. Device performance depends on the properties of the functional materials, the interfaces between the fibers and functional layers, layer uniformity, mechanical stability, and the arrangement and immobilization of nanomaterials [58].

In this section, we examine the basic structures and processing characteristics of solution-processed fiber-shaped electronic devices. We then discuss representative advances in solar cells, piezoelectric devices, and other ambient energy harvesters, followed by batteries and supercapacitors for energy storage and functional devices including sensors and light emitters. Finally, we consider how the structural and electrical properties of ferroelectric nanotube composites could be used to develop multifunctional fiber-shaped electronics.

## 5.1 Structures and fabrication

Fiber-shaped electronic devices are constructed on one-dimensional structures that extend continuously along their length. Here, the term “fiber-shaped” is not restricted to conventional textile fibers or yarns. Metal wires such as Ti, Ag, and Pt often serve simultaneously as the central support and an electrode. Functional layers, including semiconductors, light absorbers, piezoelectric materials, conducting polymers, and sensing materials, can be formed on these one-dimensional substrates. Alternatively, the functional materials themselves can be processed into fibers by electrospinning or wet spinning. Functional particles or nanomaterials can also be incorporated into polymers before spinning to impart electrical, optical, or mechanical properties to the resulting fibers [59].

On these supports, fiber-shaped devices can adopt different architectures depending on the arrangement of their electrodes and functional layers. Representative examples include core–shell structures, in which the electrodes and functional layers are formed sequentially around a central support; twisted structures assembled from two or more elongated components with different functions; and woven structures in which multiple fiber-shaped devices intersect to form a textile. Core–shell architectures allow successive functional layers to be formed on a single one-dimensional substrate. Twisted architectures provide a relatively simple way to combine components with different functions. Woven architectures extend individual devices over a large area and integrate multiple functions within one textile. Individual fiber-shaped devices can also be incorporated into textiles by weaving, knitting, or embroidery, providing basic components for clothing with integrated electronic functions [57]. Figure 19 summarizes this progression from individual functional fibers (Fig. 19a) through weaving (Fig. 19b) to an interconnected smart textile system (Fig. 19c) [56].

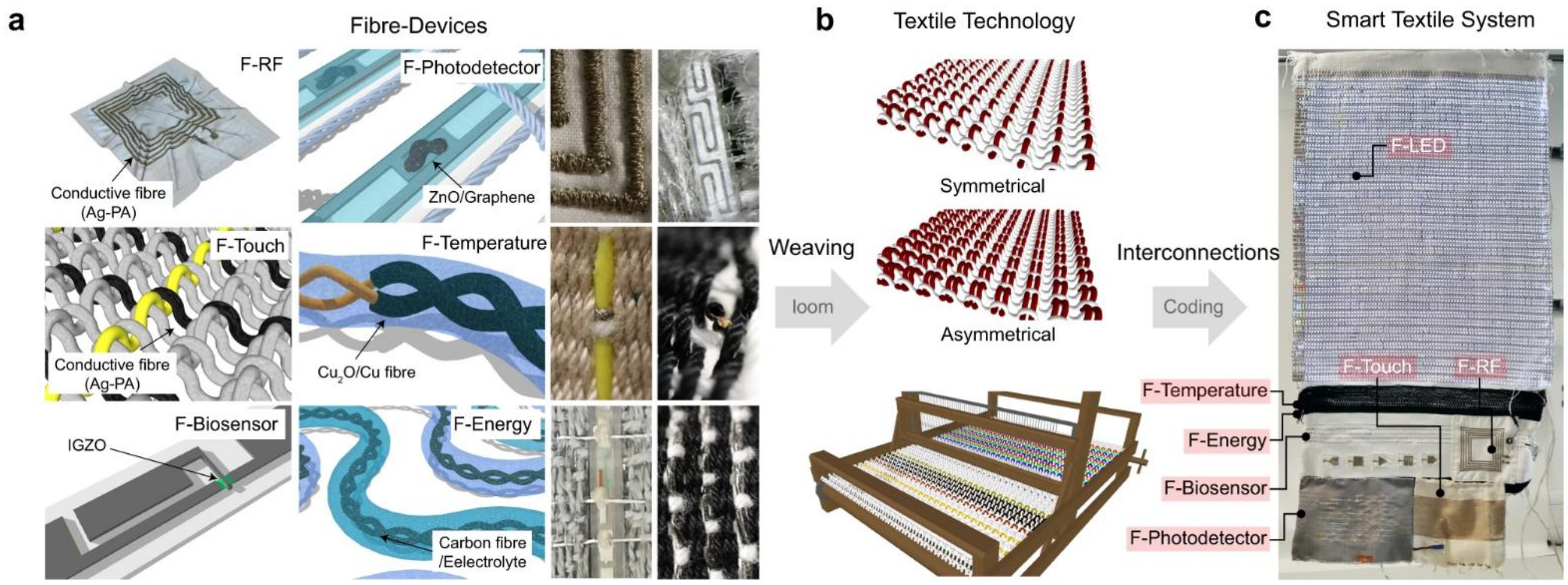

**Fig. 19** Integration of textile engineering and electronics for the fabrication of a smart textile display system. (a) Schematics and photographs of fiber-shaped devices. (b) Textile fabrication by weaving. (c) An integrated smart textile system [56]

## 5.2 Energy harvesting

Long-term operation of wearable systems requires technologies that reduce dependence on external power supplies by harvesting energy from the surrounding environment. Energy harvesting devices convert the energy available from light, motion, vibration, or moisture-associated processes into electrical energy. Their integration into textiles can provide distributed power generation without a separate bulky power source. However, the available energy varies with environmental conditions and user activity, making it necessary to consider both electrical output and conversion efficiency under realistic operating conditions. The following subsections focus on fiber-shaped solar cells, piezoelectric devices, and other ambient energy harvesters.

### 5.2.1 Fiber-shaped solar cells

Fiber-shaped solar cells implement photovoltaic structures on one-dimensional substrates. They operate by separating photogenerated charges in the photoactive layer and collecting them at the electrodes. Organic semiconductors and perovskites are representative photoactive materials that have been extensively investigated for photovoltaic applications [60, 61]. Organic semiconductors are molecular or polymeric materials that can offer mechanical compliance under bending. Their optical and electrical properties can also be tailored through molecular design. Perovskites combine strong optical absorption and favorable optoelectronic properties with solution processability. However, their crystalline thin films can develop cracks at grain boundaries or interfaces during repeated bending. Dye-sensitized solar cells have also been investigated as mechanically stable fiber-shaped devices. In these structures, a solid or gel electrolyte can provide ion transport while also serving as a mechanical buffer and protective layer for the electrodes and functional layers. A recent study demonstrated clothing integrating fiber gel dye-sensitized solar cells and fiber lithium-ion batteries (Fig. 20a). The current density–voltage curves show higher current densities for cells with interlaced interfaces (Fig. 20b). The devices also retained more than 90% of the initial power conversion efficiency after 5000 bending and twisting cycles (Fig. 20c) [62]. Accordingly, the design of fiber-shaped solar cells must consider the continuity of functional layers on curved substrates, contact between the electrodes and functional layers, and resistance to repeated bending and abrasion, in addition to the properties of the photoactive materials. Once the devices are integrated into textiles, the fiber arrangement and illumination direction can introduce shading. The textile architecture and light-collection conditions must therefore be designed together with the individual devices.

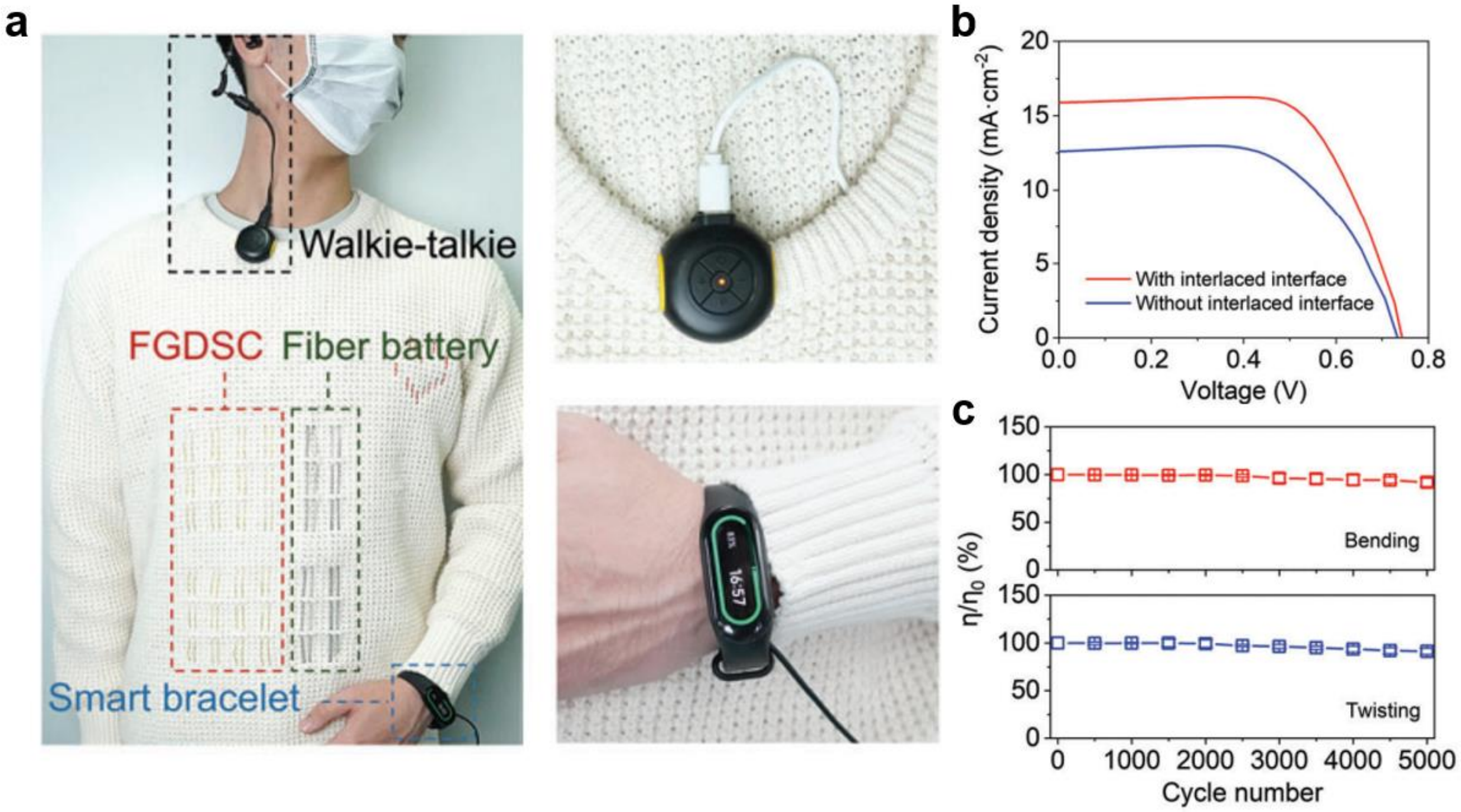

**Fig. 20** Properties of fiber gel dye-sensitized solar cells (FGDSCs) with interlaced interfaces. (a) Clothing integrating FGDSCs and fiber lithium-ion batteries to charge a walkie-talkie and a smart bracelet. (b) Current density–voltage (J–V) curves of FGDSCs with and without interlaced interfaces. (c) Mechanical stability under repeated bending and twisting [62]

### 5.2.2 Fiber-shaped piezoelectric devices

For mechanical energy harvesting, piezoelectric devices use the direct piezoelectric effect, in which mechanical deformation changes electrical polarization and generates an electrical response. Fiber-shaped piezoelectric devices can convert mechanical energy from walking, joint bending, and breathing into electrical energy, making them potential energy harvesters for wearable systems. Because they transduce mechanical stimuli such as pressure and bending into electrical signals, they can also function as self-powered sensors for motion and pressure.

To implement this conversion, piezoelectric polymers such as poly(vinylidene fluoride) (PVDF) and poly(vinylidene fluoride-co-trifluoroethylene), together with inorganic piezoelectric materials such as ZnO and $BaTiO_3$, have been widely investigated for fiber-shaped piezoelectric devices (Fig. 21) [63, 64]. PVDF-based polymers are lightweight, flexible, and readily processed into fibers by solution-based techniques, including electrospinning. Their piezoelectric performance nevertheless depends strongly on crystal phase, polymer chain orientation, and polarization state. Control of electrospinning conditions, mechanical drawing, and electrical poling is therefore important for promoting piezoelectrically active phases and dipole alignment.

Building on these material properties, composite structures have also been investigated to combine polymer flexibility with the high piezoelectric response of inorganic materials. Representative approaches include dispersing piezoelectric nanoparticles such as $BaTiO_3$ in PVDF-based polymers before electrospinning, and growing ZnO nanowires on existing fibers or conductive one-dimensional substrates [63, 64]. Figure 21 illustrates this approach using PVDF/$BaTiO_3$ composite nanofibers, with distinct voltage responses under normal operating and faulty machine conditions [63]. In these composites, the inorganic material content, dispersion, and interfacial bonding influence both the piezoelectric response and mechanical stability. Reproducible electrical output under repeated bending and deformation therefore requires suppression of cracking and delamination in the piezoelectric layer, together with stable electrical contact at the electrodes.

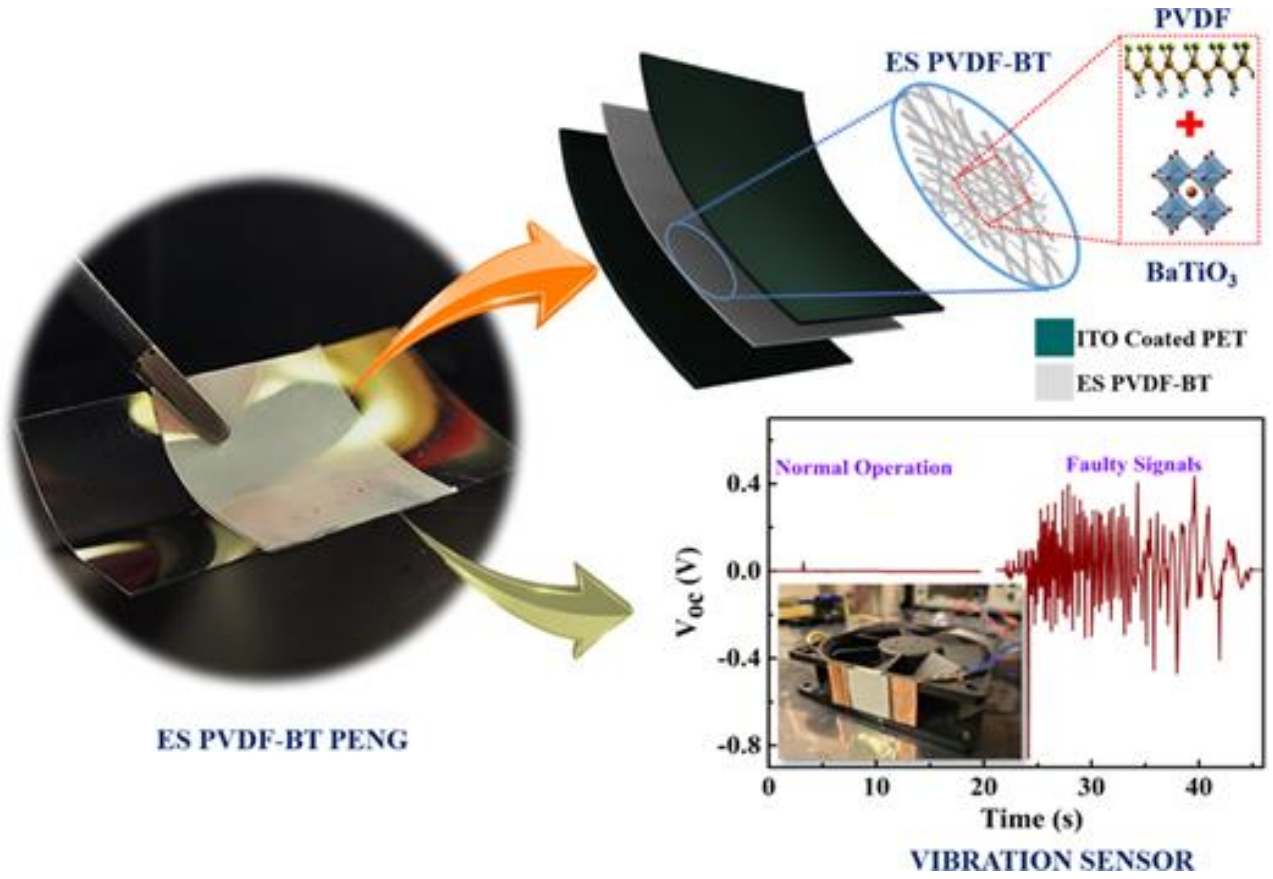

**Fig. 21** Structure of a piezoelectric nanogenerator based on PVDF/$BaTiO_3$ composite nanofibers and its application to machine condition monitoring through vibration sensing [63]

### 5.2.3 Fiber-shaped generators based on moisture and ambient energy

Beyond light and mechanical motion, moisture-based fiber-shaped generators produce electrical energy through interactions between water and functional materials. Reported approaches include ion transport induced by the adsorption or absorption of atmospheric moisture and the use of concentration and electrical potential differences associated with liquid transport along fibers and subsequent evaporation [65]. The spatial distributions of water and ions, surface charge properties, and interfaces between the electrodes and functional layers influence charge separation and transport. Device design therefore requires sufficient moisture uptake together with directional pathways for mass and charge transport.

To exploit these interactions, hygroscopic polymers, conducting polymers, and ionic functional materials can be deposited on fiber surfaces or incorporated into the fibers by solution processing. For example, a device with a poly(3,4-ethylenedioxythiophene):poly(styrenesulfonate) (PEDOT:PSS) functional layer on silk yarn generated electrical output through water transport and ion-selective interactions at the surface. Figure 22 outlines the PEDOT:PSS/divinyl sulfone (DVS) coating of silk yarn and its subsequent integration into textiles by sewing. Multiple devices were connected to charge a capacitor [66]. The output depends on water supply, evaporation rate, ambient humidity, and ionic composition. Water transport pathways and the stability of the functional layer in the presence of water must therefore be considered together. Sustained output particularly requires a structure that maintains an asymmetric distribution of water or ions. This approach could enable energy harvesting from processes involving sweat or ambient moisture in wearable environments.

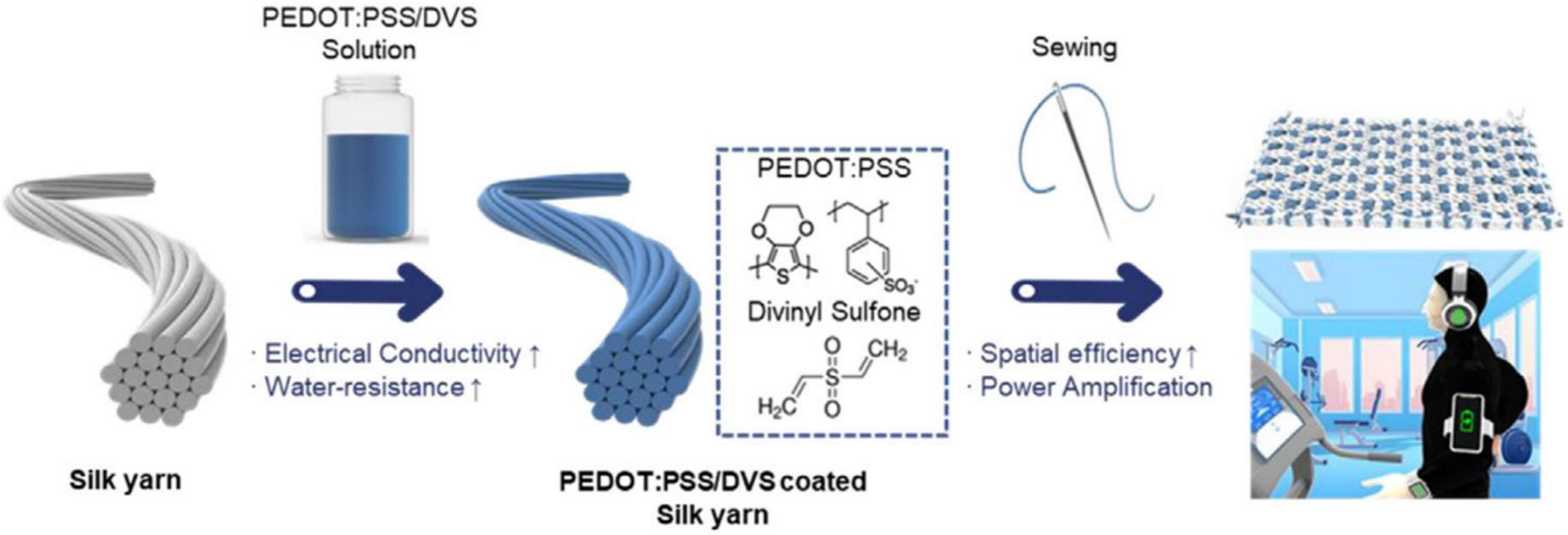

**Fig. 22** Fabrication of a transpiration-driven electrokinetic power generator based on silk yarn coated with PEDOT:PSS and divinyl sulfone (DVS) [66]

## 5.3 Energy storage

The power generated by fiber-shaped energy harvesters varies with environmental conditions and body movements and is often intermittent. Energy storage devices are therefore needed to provide a stable power supply for practical wearable systems. Batteries and supercapacitors are the main device types used for this purpose.

### 5.3.1 Fiber-shaped batteries

Fiber-shaped batteries store and release energy through reversible electrochemical reactions at the positive and negative electrodes. Metal wires, carbon fibers, or conductive yarns commonly serve as electrode supports and current collectors. Active materials are deposited on their surfaces, and the electrodes are assembled with an electrolyte and separator. As in fiber-shaped solar cells, reported architectures include parallel and twisted electrode arrangements, as well as coaxial structures in which the constituent layers surround a central support [67].

For these architectures, battery electrodes can be prepared by coating active material slurries onto metal wires or carbon-based fibers, followed by incorporation of the electrolyte. Wet spinning of functional materials and extrusion of electrode materials and polymer electrolytes have also been investigated to produce continuous fiber-shaped battery components. Gel electrolytes are particularly suitable for flexible fiber-shaped batteries because they suppress electrolyte leakage, provide pathways for ion transport, and help maintain mechanical contact between the cell components.

Early studies focused extensively on lithium-ion systems because of their potential for high energy density. However, their use in wearable devices presents challenges associated with organic electrolyte leakage, encapsulation, and sensitivity to moisture and oxygen. More recently, aqueous zinc-ion batteries have attracted attention because they use nonflammable aqueous electrolytes [67, 68]. Dendrite growth and side reactions at the Zn electrode, together with interfacial instability under repeated deformation, remain important challenges. The Ragone plot in Fig. 23 compares the volumetric energy and power densities of representative lithium-ion, zinc-based, and other fiber-shaped batteries [67].

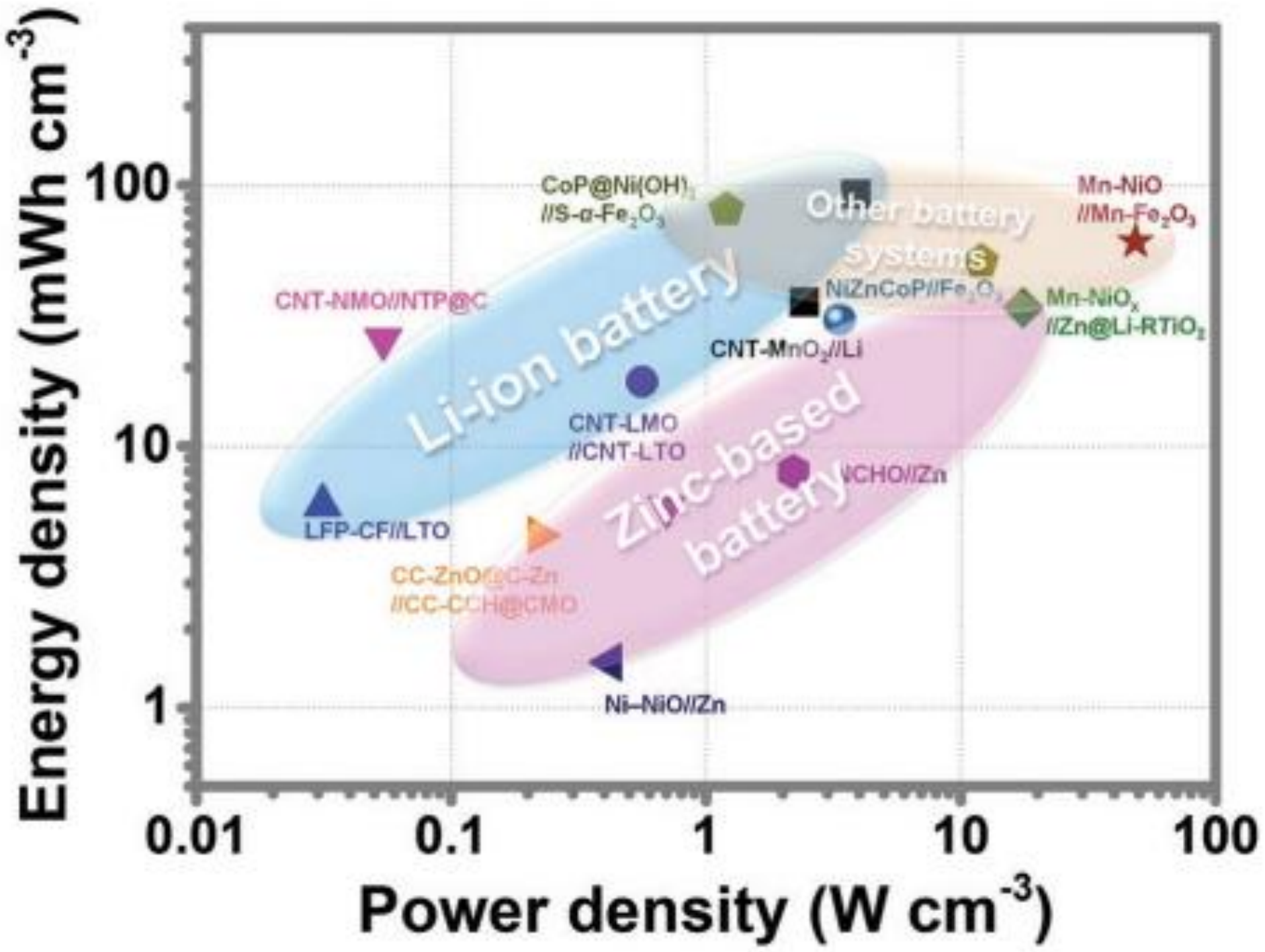

**Fig. 23** Ragone plot of representative fiber-shaped batteries, with energy and power densities normalized to the total volume of the active materials within the batteries [67]

### 5.3.2 Fiber-shaped supercapacitors

Complementing batteries, supercapacitors store energy through electrical double-layer formation at electrode–electrolyte interfaces or rapid redox reactions at or near the electrode surface. They generally have lower energy density than batteries but offer faster charging and discharging, higher power density, and longer cycle life. These characteristics are useful for wearable devices that require brief periods of high power. A fiber-shaped architecture also allows supercapacitors to be incorporated directly into textiles while accommodating repeated bending and twisting.

For such textile integration, fiber-shaped supercapacitors can be fabricated by coating dispersions of functional materials onto conductive wires or fibers, by electrochemically depositing active materials, or by directly wet spinning electrode fibers from carbon nanotubes (CNTs), graphene, or conducting polymers [69]. Parallel and twisted arrangements of two electrode fibers are widely used. Coaxial architectures can instead integrate the electrodes and electrolyte within a single fiber. Performance depends on the specific surface area of the electrodes, a pore structure that allows rapid electrolyte ion transport into the electrode, and continuous electronic conduction pathways. Gel electrolytes can suppress leakage while preserving flexibility. Stable contact at the electrode–electrolyte interfaces must therefore be maintained during repeated deformation.

Regarding electrode composition, carbon materials such as CNTs, graphene, and activated carbon are widely used as electrode materials. To increase specific capacitance, they can be combined with conducting polymers such as polyaniline, polypyrrole, and poly(3,4-ethylenedioxythiophene), metal oxides such as $MnO_2$, or two-dimensional materials such as MXenes [70]. Carbon materials provide electronic conduction and mechanical stability, whereas conducting polymers and metal oxides can contribute additional charge storage through redox reactions. Combining these materials is therefore a common strategy for providing both conductive pathways and electrochemically active surfaces. At the device level, series connection increases the operating voltage, as illustrated by the six-supercapacitor circuit in Fig. 24a. The corresponding cyclic voltammetry curves show an extended voltage window (Fig. 24b), and the assembled device was used to power a light-emitting diode (LED) (Fig. 24c) [70].

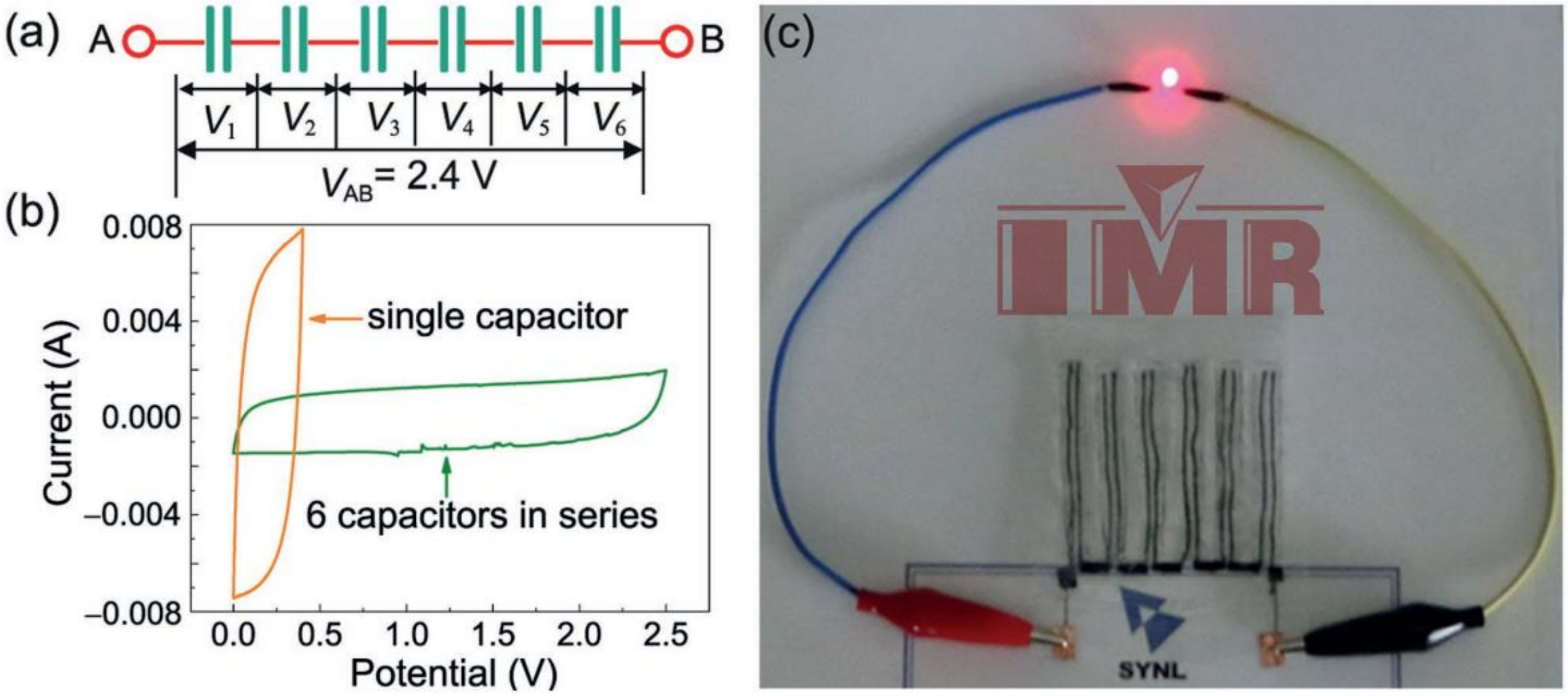

**Fig. 24** (a) Equivalent circuit of six supercapacitors connected in series. (b) Cyclic voltammetry (CV) curves of a single supercapacitor and six supercapacitors connected in series. (c) Photograph of the assembled device powering a light-emitting diode (LED) [70]

### 5.4 Energy utilization

Harvested and stored energy can be used for light emission, signal processing, and sensing. When these functions are implemented in fiber-shaped structures, the devices can be integrated into textiles with energy harvesters and storage components, allowing energy generation, storage, and utilization within a single wearable system [71]. Figure 25a illustrates the photodetector, supercapacitor, transistor, and light-emitting device structures, whereas Fig. 25b shows their integration into textiles in the weft direction. Practical integration requires consideration of operating voltage, power consumption, electrical interconnections, and signal transmission, as well as the mechanical stability of each device.

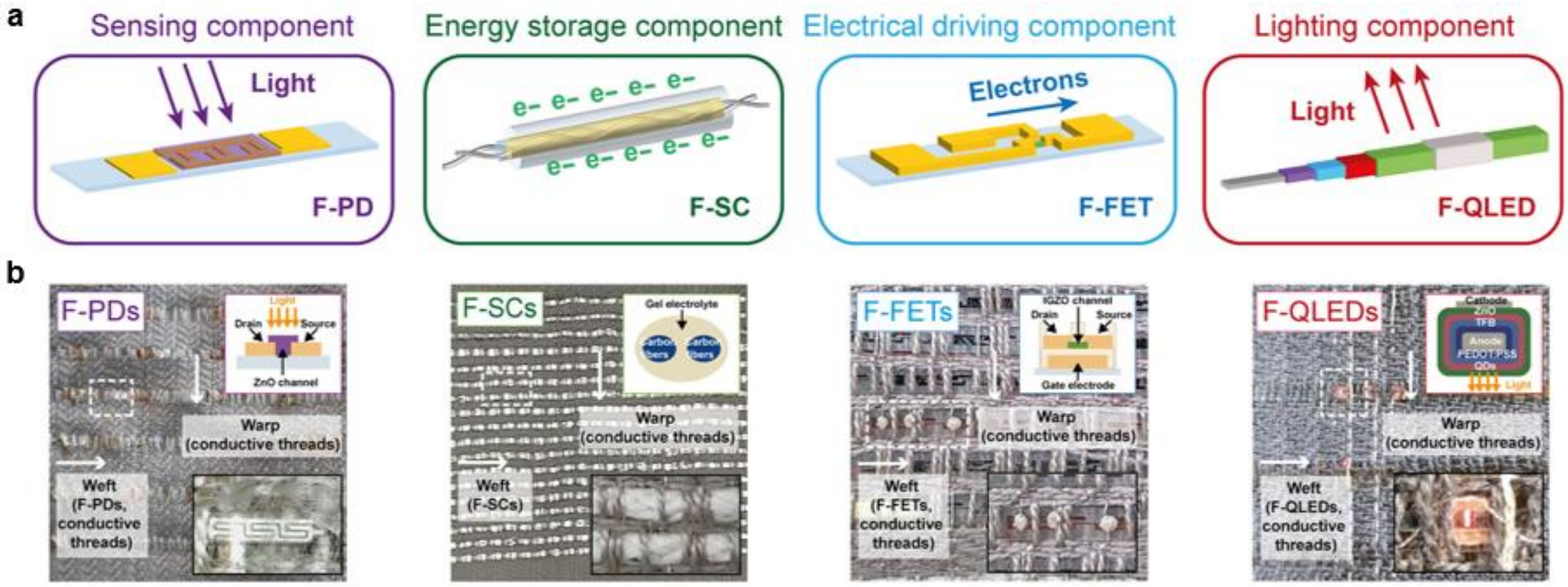

**Fig. 25** (a) Schematics of a fiber-shaped photodetector (F-PD) for sensing, a fiber-shaped supercapacitor (F-SC) for energy storage, a fiber-shaped field-effect transistor (F-FET) for electrical driving, and a fiber-shaped quantum dot light-emitting diode (F-QLED) for light emission. (b) Photographs of F-PDs, F-SCs, F-FETs, and F-QLEDs integrated into textiles in the weft direction. Each inset illustrates the structure of the corresponding device [71]

### 5.4.1 Fiber-shaped light-emitting devices

Organic light-emitting diodes (OLEDs) emit light through the recombination of electrons and holes injected from the electrodes into an emissive layer. Fiber-shaped OLEDs implement this multilayer structure on elongated or cylindrical substrates. They can be incorporated directly into textiles to provide lighting for safety or to display information.

For these multilayer structures, both solution and vacuum processes are used to fabricate fiber-shaped light-emitting devices. Solution-processable materials used in polymer light-emitting diodes, quantum dot light-emitting diodes (QLEDs), and light-emitting electrochemical cells allow functional layers to be deposited on curved substrates by dip coating or continuous coating. For example, fiber-shaped QLEDs have been fabricated by sequential dip coating of a quantum dot emissive layer and polymer charge transport layers. Fiber-shaped polymer light-emitting electrochemical cells, consisting of a light-emitting polymer and ionic components, have also been fabricated entirely by solution processing to produce weavable light-emitting fibers [71, 72].

However, sequential solution deposition of multiple functional layers requires careful solvent selection because the solvent used for an upper layer can dissolve or damage an underlying layer. Process design must therefore account for solvent selectivity and the resulting interfaces. Uniform layer thickness and controlled surface roughness are also important on cylindrical substrates. Once the devices are integrated into textiles, encapsulation is needed to protect the emissive layers from moisture and oxygen, in addition to maintaining resistance to repeated bending and abrasion. Fiber-shaped OLEDs have also been woven into matrix-addressable textile displays in which individual emission sites can be selectively driven [73].

### 5.4.2 Fiber-shaped transistors

Transistors are active devices that control the current between source and drain electrodes through a gate input, enabling signal switching and amplification. Their fabrication requires precise placement of the electrodes, semiconductor channel, and gate dielectric, making them more complex than fiber-shaped devices formed by a simple functional coating. Early fiber-shaped field-effect transistors were primarily fabricated by sequential deposition of dielectric and semiconductor layers on metal microwires or on elongated glass or polymer substrates. For example, coaxial devices consisting of a gold microfiber gate surrounded by a polymer dielectric and an organic semiconductor have been reported. Their insertion into textiles alongside conventional fibers demonstrated their potential for electronic textile applications [74].

Electrochemical transistors have been investigated as an approach to relaxing some of these structural constraints. In organic electrochemical transistors (OECTs), ions from an electrolyte enter or leave a conducting polymer channel and change its doping state. This mechanism enables current modulation at low voltages without requiring a thin, uniform solid gate dielectric. Devices have been reported using cotton or silk yarns coated with PEDOT:PSS as channels and electrodes. More recently, conductive fibers have also been prepared by directly wet spinning PEDOT:PSS [75, 76].

In many fiber-shaped OECTs, a liquid electrolyte, ion gel, or hydrogel is placed at the intersection of two fibers to provide ionic coupling between the gate and channel. In these architectures, the transistor is formed when functionalized fibers and an electrolyte are combined within the textile; therefore, a single isolated fiber does not necessarily function as a complete transistor. This arrangement is useful for forming active devices at textile intersections and amplifying sensor signals locally. However, large-scale integration still requires improvements in electrolyte stability, device uniformity, wiring, and control of the fiber intersections. Woven fiber-shaped OECTs are now being investigated for ion sensing, physiological signal monitoring, and simple logic circuits.

### 5.4.3 Fiber-shaped gas and environmental sensors

Gas sensors can detect the surrounding chemical environment through changes in electrical properties caused by the adsorption or reaction of gas molecules with a sensing material. In chemiresistive sensors, charge transfer or surface reactions alter carrier concentrations and conduction pathways, leading to a change in resistance. Coating fibers with sensing materials such as conducting polymers, CNTs, graphene, or metal oxides, or incorporating these materials into the fibers, can provide a large accessible surface area as well as compatibility with textile integration. Fiber and textile architectures have been widely investigated for wearable detection of gases, including $NH_3$, $NO_2$, and $H_2$. Sensing-layer thickness, porosity, surface area, and gas diffusion pathways are important design parameters for achieving high sensitivity and a rapid response [77].

Beyond gas detection, fiber-shaped environmental sensors can also detect humidity and monitor human respiration. Hygroscopic or conducting polymers incorporated into fibers can transduce moisture uptake into changes in resistance or capacitance, allowing humidity variations during breathing to be measured. A recent study reported monitoring of respiratory rate and depth using a humidity sensor formed by depositing PEDOT:PSS on fiber surfaces [78].

However, practical integration of these sensors into clothing requires evaluation of temperature and humidity cross-sensitivity, signal changes under repeated deformation, washability, and long-term baseline drift, in addition to sensitivity, response, and recovery times. For wearable applications, the ability to maintain reproducible signals after repeated wear and washing is often more relevant to practical use than a high sensitivity measured in a single short-term test.

### 5.5 Summary and outlook

Solution-processed fiber-shaped electronics enable energy harvesting, storage, and utilization within textiles by depositing functional materials on one-dimensional structures or by processing the materials themselves into fibers. Although these devices differ in operating principle and architecture, they share the need to control material uniformity and interfaces on curved or elongated substrates and to maintain stable performance under repeated bending and deformation. Their extension to practical wearable systems also requires reliable electrical interconnections, mechanical durability, and a balance between harvested and consumed energy.

Building on these advances, our research aims to clarify the relationships among ferroelectric nanotube structure, polarization, and piezoelectric response and to extend these materials to flexible fiber-shaped electronics through solution processing. Particular directions include the effects of nanotube wall thickness and geometry, together with interfacial interactions in composites containing perovskite nanocrystals. Preparing dispersions of presynthesized nanotubes and subsequently depositing and aligning them on one-dimensional substrates could reduce processing constraints associated with the thermal or chemical sensitivity of flexible substrates. Combining these structures with flexible metal electrodes offers a route to investigating fiber-shaped nanogenerators and multifunctional wearable devices that integrate energy harvesting and sensing.

## 6 Conclusions and outlook

The studies reviewed here connect the four complementary elements of functional material design. Template-directed fabrication establishes control over the geometry of the ferroelectric nanotubes. XAS can reveal the element-specific coordination and electronic anisotropy. Growth and surface engineering can improve the optical efficiencies and stabilities of halide perovskite nanocrystals. Solution processing transfers functional materials into fibers that can harvest, store, and use energy. Together, these directions provide a framework for relating the fabrication, local structure, and device function rather than treating them as independent stages.

For ferroelectric nanotubes, the central opportunity is to use the radius, wall thickness, and boundary conditions to investigate the coupling between the curvature, strain gradients, polarization, and domain structure. The fabrication of thin tube walls and demonstration of piezoelectric energy harvesting have established a practical starting point. Progress requires correlations among the measured strain distribution, local ionic coordination, polarization configuration, and electrical response. In particular, the predicted enhancements associated with surface stress and confinement should be tested over a controlled geometry series and compared with models that include actual elastic and electrostatic boundary conditions.

Growth and compositional control tune the emission of halide perovskite nanocrystals, while surface passivation and encapsulation can improve emission efficiency and stability. These advances provide the basis for integrating nanocrystals as light-emitting components in ferroelectric nanotubes. An important next step is to determine how nanotube polarization and nanocrystal surface chemistry affect the interfacial charge transfer and emission. Comparing the photoluminescence quantum yield and decay dynamics before and after integration and across independently verified polarization states of the same hybrid could help distinguish the changes associated with interface formation from those associated with polarization. In fiber-based applications, the stability of optical response must be evaluated under repeated bending.

Fiber-shaped electronics provide a route from these materials to textile-compatible systems. Their established device functions include photovoltaic and piezoelectric energy harvesting, electrochemical storage, light emission, transistor operation, and environmental sensing. Preforming the active material and subsequently dispersing, coating, or aligning it on a fiber can reduce conflicts between the synthesis conditions and substrate tolerance. Additionally, functional integration requires continuous electrodes, stable interfaces, compatible encapsulation, and a balance between harvested energy and device consumption. These requirements connect the material-level performance to the operation of a complete wearable system.

Advances in fabrication create opportunities to investigate new physics, and physical understanding provides design criteria for future structures [15]. The proposed ferroelectric nanotube–nanocrystal–fiber platform follows this reciprocal relationship. Its development will benefit from combining controlled geometry with local structural analysis and interface chemistry while evaluating each functional improvement within the relevant device conditions. This approach can extend the study of ferroelectric nanostructures from the preparation of particular shapes to the deliberate design of spatially organized properties and flexible electronic functions.

# Statements and Declarations

## Acknowledgments

This work was supported by the National Research Foundation of Korea (NRF) grant funded by the Korean Government (MSIT) (No. RS-2025-02217073).

## Competing interests

The authors declare no competing interests.

## Author contributions

S.D.B., H.S.L., D.Y.C., and J.W.C. supervised the experiments. J.H., S.T., D.G.H., J.Y.H., and S.H.Y. performed the measurements and wrote the paper. All authors discussed the results.

## Data availability

The data and examples discussed in this review have been presented in the cited publications and original Korean articles. The data generated and analyzed during the current study are available from the corresponding author upon reasonable request.